\documentclass[twocolumn,aps,prd,amsmath,amssymb,nofootinbib]{revtex4}
\usepackage{verbatim}
\usepackage{tabularx}
\usepackage{array}
\newcolumntype{Y}{>{\centering\arraybackslash}X}
\usepackage{makecell}
\usepackage{booktabs}  
\usepackage[utf8]{inputenc}
\usepackage{multirow}
\makeatletter
\renewcommand{\fnum@figure}{Fig.~ \thefigure}
\makeatother
\usepackage{amsfonts}
\usepackage{pstricks}
\usepackage{bm}
\usepackage{amsmath}
\usepackage{amssymb}
\usepackage{color}
\usepackage[all]{xy}
\usepackage{comment}
\usepackage{epstopdf,epsfig}
\def\be{\begin{equation}}
\def\ee{\end{equation}}
\def\bea{\begin{eqnarray}}
\def\eea{\end{eqnarray}}
\usepackage{float}
\usepackage{xcolor}
\usepackage{graphicx}
\usepackage{subcaption}
\usepackage{microtype}
\usepackage[
    colorlinks=true,
    linkcolor=blue,     
    citecolor=red,      
]{hyperref}

\usepackage{scalerel}
\usepackage{tikz}
\usetikzlibrary{svg.path}

\definecolor{orcidlogocol}{HTML}{A6CE39}
\tikzset{
  orcidlogo/.pic={
    \fill[orcidlogocol] svg{M256,128c0,70.7-57.3,128-128,128C57.3,256,0,198.7,0,128C0,57.3,57.3,0,128,0C198.7,0,256,57.3,256,128z};
    \fill[white] svg{M86.3,186.2H70.9V79.1h15.4v48.4V186.2z}
                 svg{M108.9,79.1h41.6c39.6,0,57,28.3,57,53.6c0,27.5-21.5,53.6-56.8,53.6h-41.8V79.1z M124.3,172.4h24.5c34.9,0,42.9-26.5,42.9-39.7c0-21.5-13.7-39.7-43.7-39.7h-23.7V172.4z}
                 svg{M88.7,56.8c0,5.5-4.5,10.1-10.1,10.1c-5.6,0-10.1-4.6-10.1-10.1c0-5.6,4.5-10.1,10.1-10.1C84.2,46.7,88.7,51.3,88.7,56.8z};
  }
}

\newcommand\orcidicon[1]{\href{https://orcid.org/#1}{\mbox{\scalerel*{
\begin{tikzpicture}[yscale=-1,transform shape]
\pic{orcidlogo};
\end{tikzpicture}
}{|}}}}
\begin{document}

\title{\bf Higher-Order GUP Cosmology with Interacting Ricci Holographic Dark Energy: Horizon Thermodynamics and Cosmic Evolution}

\author{Carlos E. Romero-Figueroa\textsuperscript{\orcidicon{0000-0001-5548-7766}}\textsuperscript{1}}
\email{\raggedright
carlosed.romero@correo.nucleares.unam.mx
}

\author{Carlos Rodriguez-Benites\textsuperscript{\orcidicon{0000-0001-9437-6364}}\textsuperscript{2}}
\email{\raggedright
cerodriguez@unitru.edu.pe
}

\affiliation{\hspace{1cm}\\ \mbox{$^1$Instituto~de~Ciencias~Nucleares,~Universidad~Nacional~Aut\'onoma~de~M\'exico,}\\ \mbox{AP~70543,~Mexico~City,~Mexico}}

\affiliation{\mbox{$^2$GRACOCC \& DIFILOFI research groups, Departamento Académico de Física, Facultad de Ciencias Físicas y Matemáticas,}\\ 
\mbox{Universidad Nacional de Trujillo, Av. Juan Pablo II s/n, Trujillo, Perú}}

\date{\today}

\begin{abstract}
We investigate the thermodynamics and cosmological dynamics of the apparent horizon in a FLRW universe filled with interacting Ricci-type holographic dark energy within the framework of a higher-order generalized uncertainty principle (GUP). Quantum-gravitational corrections, characterized by a GUP deformation parameter $\zeta$, modify the Friedmann equations and influence the evolution of the dark sector. We derive the corresponding cosmological equations, construct the thermodynamic description of the apparent horizon, and analyze the stability properties of the system. In addition, we perform a phase-space analysis to investigate the stability and attractor structure of the cosmological solutions, and examine the impact of the interaction and GUP corrections on the expansion history and late-time cosmic acceleration.
\\

\end{abstract}

\maketitle
\tableofcontents
\section{Introduction}
The interplay between quantum-gravitational effects, holographic dark energy \cite{gonzalez2026cosmological,rodriguez2026interacting}, and horizon thermodynamics \cite{cai2005first,cai2007unified} provides an interesting framework for exploring quantum corrections to the cosmological evolution of the Universe. In particular, the generalized uncertainty principle (GUP) introduces a minimal measurable length and modifies the entropy of gravitational horizons \cite{maggiore1993algebraic,myung2007black,nouicer2007quantum}. Through the first law of thermodynamics applied to the apparent horizon, these corrections can lead to modified Friedmann equations and modified cosmological dynamics \cite{Lidsey:2009xz,okcu2024investigation,du2022new,feng2024phase,romero2026quasi}.

Holographic dark energy provides a phenomenological description of cosmic acceleration by relating the dark-energy density to an infrared cutoff motivated by the holographic principle \cite{cohen1999effective,li2004model,wang2017holographic}. The Ricci-scale prescription, originally proposed in Ref.~\cite{Gao2009Ricci}, connects the dark-energy density to the local spacetime curvature. Its interacting extensions have also been investigated, showing how energy exchange between dark matter and dark energy can modify the cosmological evolution \cite{Duran2011Ricci,suwa2010observational,rodriguez2026interacting}.

Furthermore, dynamical-systems methods have become a standard tool in cosmology for examining the qualitative and asymptotic behavior of cosmological models. By expressing the cosmological field equations as autonomous systems, it is possible to identify critical points, determine their stability, and characterize the different stages of cosmic evolution \cite{bahamonde2018dynamical}. These techniques have been extensively applied to dark-energy scenarios, including interacting holographic models \cite{mishra2019stability,cid2024modified}. In particular, recent studies of modified holographic Ricci dark energy have used phase-space analysis to investigate the existence and stability of cosmological solutions and their implications for the late-time accelerated expansion. Despite these developments, although higher-order GUP corrections have already been investigated in cosmological settings \cite{Lidsey:2009xz,okcu2024investigation,paliathanasis2025challenging}, their incorporation into an interacting holographic Ricci dark-energy model, together with a unified analysis of apparent-horizon thermodynamics and cosmological dynamics, remains comparatively unexplored.

The paper is organized as follows. In Sec.~\ref{sec FLRW equations}, we introduce the higher-order GUP framework and the interacting Ricci-type holographic dark-energy model, deriving the modified Friedmann equations. In Sec.~\ref{thermo sec}, we investigate apparent-horizon thermodynamics, construct the perturbative fundamental relation, and analyze the entropy and temperature profiles. In Sec.~\ref{sec:gup-dynamics}, we formulate the cosmological equations as an autonomous dynamical system and examine the evolution of the Hubble parameter, the critical points and their stability, the exact Einstein limit, and the resulting phase portraits and expansion histories. We also discuss the physically admissible regions and compare the cosmological evolution with flat $\Lambda$CDM. Finally, Sec.~\ref{concl sec} presents our conclusions.

\section{Cosmological Setup}
\label{sec FLRW equations}
Throughout this work, we adopt units where $G =c=\hbar= k_B = 1$. Accordingly, the entropy and deformation parameter scale as $[S] = [\zeta] = L^2$, while the internal energy scales as $[U] = L$, where $L$ denotes an arbitrary unit of length. 

\subsection{Higher-Order GUP Cosmology}
In this work, we adopt the higher-order GUP proposed in Ref.~\cite{du2022new}, which incorporates a unified fundamental
minimal length scale. The corresponding modified uncertainty relation is given by
\begin{equation}
\Delta x \Delta p \geq
\frac{\hbar}{2}
\left(
\frac{1}{1 + 16\zeta/(\Delta x)^2}
\right),
\label{GUP}
\end{equation}
where $\Delta x$ and $\Delta p$ denote the position and momentum uncertainties,
respectively, and $\zeta=\zeta_0\ell_p^2$ is the GUP deformation parameter, with
$\ell_p$ the Planck length. This proposal predicts a unique minimum measurable
length, $\Delta x_{\rm min}=4\sqrt{|\zeta|}$, which is independent of the sign of the deformation parameter. The cosmological implementation of this GUP was developed in
Ref.~\cite{feng2024phase,romero2026quasi}, where the modified Friedmann equations were derived
from the thermodynamic description of the apparent horizon. For a homogeneous
and isotropic Friedmann--Lemaître--Robertson--Walker (FLRW) universe, the metric is given by
\begin{equation}
ds^{2}
=
h_{ab}\,dx^{a}dx^{b}
+
R^{2}
\left(
d\theta^{2}
+
\sin^{2}\theta\,d\phi^{2}
\right),
\label{metricFLRW}
\end{equation}
with
\begin{equation}
h_{ab}
=
\mathrm{diag}
\left(
-1,\,
\frac{a^{2}(t)}{1-kr^{2}}
\right),
\qquad
R(t,r)=a(t)r,
\end{equation}
where $k=0,\pm1$ denotes the spatial curvature. The corresponding apparent
horizon is located at \cite{sanchez2023thermodynamics,sanchez2025thermodynamics}
\begin{equation}
R_A=
\frac{1}{\sqrt{H^2+k/a^2}},
\label{Rhorizon}
\end{equation}
where $H=\dot a/a$ denotes the Hubble parameter. The apparent horizon,
being a marginally trapped surface, possesses an associated surface gravity
$\kappa$ and the corresponding geometric horizon temperature
$T_A$~\cite{hayward1998unified,cai2005first,cai2007unified}
\begin{equation}
\begin{aligned}
\kappa
&=
\frac{1}{2\sqrt{-h}}
\frac{\partial}{\partial x^a}
\left(
\sqrt{-h}\,h^{ab}
\frac{\partial R}{\partial x^b}
\right),
\\[2mm]
T_A
&=
\frac{\kappa_A}{2\pi}
=
\frac{1}{2\pi R_A}
\left(
1-\frac{\dot R_A}{2HR_A}
\right).
\end{aligned}
\label{surf_horizon}
\end{equation}
where $h$ denotes the determinant of the metric $h_{ab}$. In the
quasi-static limit, $\dot R_A\ll HR_A$, the horizon temperature reduces to
$T_A=1/2\pi R_A$, which coincides with the Hawking temperature of a spherically symmetric black hole with horizon radius $R_A$. Another fundamental geometric quantity is the Misner--Sharp energy,
defined by~\cite{misner1964relativistic,cai2009generalized}
\begin{equation}
E=
\frac{R}{2}
\left(
1-
h^{ab}
\frac{\partial R}{\partial x^a}
\frac{\partial R}{\partial x^b}
\right).
\label{MSenergy}
\end{equation}
For an FLRW universe satisfying Einstein's field equations with a perfect-fluid source
\begin{equation}
T^{\mu\nu} = (\rho+ p)\,u^{\mu}u^{\nu} + p\,g^{\mu\nu},
\end{equation}
When projected onto the apparent horizon Eq.~\eqref{Rhorizon}, the MS energy reduces to the simple form $E=\rho V$, representing the total energy enclosed within a sphere of radius $R_A$. In Einstein gravity, $\rho$ corresponds to the energy density of the cosmic fluid. In modified gravity theories, however, $\rho$ should be interpreted as an effective energy density containing both the matter sector and the additional gravitational contributions induced by the underlying theory \cite{cai2009generalized}. In the present model, this effective energy density also includes the contribution from both the higher-order GUP corrections and the interacting Ricci-type holographic dark
energy (IRHDE) introduced in the next subsection.

The gravitational dynamics follows from Hayward's unified first law 
\begin{equation}
dE=A\Psi+WdV,
\label{UFL}
\end{equation}
which, after projection onto the apparent horizon, takes the thermodynamic form
\begin{equation}
dE=-T_AdS+WdV,
\label{FirstLaw}
\end{equation}
where $T_A$ denotes the geometric temperature associated with the apparent
horizon.  The GUP corrections are incorporated through the logarithmically corrected
geometric entropy \cite{feng2024phase}
\begin{equation}
S=
\frac{A}{4}
+
4\pi\zeta
\ln\left(
\frac{A}{\sigma}
\right),
\label{SGUP}
\end{equation}
where $A=4\pi R_A^2$ is the area of the apparent horizon, $\sigma$ is a positive
integration constant with dimensions of area, and the Bekenstein--Hawking
entropy is recovered in the limit $\zeta\rightarrow0$. Substituting the corrected entropy (\ref{SGUP}) into the unified first law
(\ref{FirstLaw}) and integrating the resulting thermodynamic relations, one
obtains the GUP-modified Friedmann equations~\cite{romero2026quasi}
\begin{align}
\left[
1+4\zeta
\left(
H^2+\frac{k}{a^2}
\right)
\right]
\left(
\dot H-\frac{k}{a^2}
\right)
&=
-4\pi(\rho+p),
\label{Fried_eq2}
\\
H^2+\frac{k}{a^2}
+
2\zeta
\left(
H^2+\frac{k}{a^2}
\right)^2
&=
\frac{8\pi}{3}\rho,
\label{fried_equ1}
\end{align}
which reduce to the standard Friedmann equations of Einstein gravity in the
limit $\zeta\rightarrow0$. Throughout this work, Eqs.~(\ref{Fried_eq2}) and
(\ref{fried_equ1}) constitute the gravitational sector upon which the Ricci
holographic dark energy model is constructed. For the GUP model in Eq.~\eqref{GUP}, the deformation parameter $\zeta=\zeta_0\ell_p^2$ characterizes the strength of the quantum-gravitational corrections and sets the associated minimal-length scale. Its magnitude and sign are not universally fixed: cosmological constraints from baryogenesis allow both signs, with $|\zeta_0|\lesssim10^9$~\cite{luo2023gravitational}, while Big Bang nucleosynthesis gives $|\zeta_0|\lesssim10^{84}$~\cite{luo2025new}. Although negative values remain phenomenologically viable, recent analyses of cosmological gravitational-wave backgrounds favor $\zeta>0$~\cite{feng2025stochastic}. The relevance of the GUP correction is controlled by
\begin{equation}
\epsilon_{\rm GUP}
\equiv
2\zeta\left(H^2+\frac{k}{a^2}\right),
\end{equation}
which becomes significant for $\epsilon_{\rm GUP}\gtrsim1$. For $\zeta_0=\mathcal{O}(1)$, this condition is naturally reached only at curvature scales close to the Planck scale, making the primordial Universe the regime where GUP effects are expected to be most relevant~\cite{feng2024phase,du2022new}. Nevertheless, sufficiently large $|\zeta|$ can shift this scale to lower curvatures, allowing the corrections to affect subsequent cosmological evolution and, in principle, leave imprints on later observables \cite{khanday2022effect}. In this effective description, promoting $\zeta$ to a thermodynamic variable does not imply literal fluctuations of the minimal length, but rather allows the quantum-gravitational contribution to depend on the macroscopic thermodynamic state. This provides a phenomenological link between quantum-gravity effects and cosmological observables, including cosmic microwave background (CMB) anisotropies, baryon acoustic oscillations (BAO), and large-scale structure formation~\cite{martin2001trans,kempf2001perturbation,giardino2021cosmological,khanday2022effect}.

\subsection{Interacting Ricci-Type Holographic Dark Energy (IRHDE)}

We consider an IRHDE model, in which the dark-energy density is determined by the local Ricci curvature through the Hubble parameter and its time derivative. In a spatially homogeneous and isotropic FLRW spacetime, we adopt the phenomenological form \cite{rodriguez2026interacting}
\be
\rho_x=
3\left(
\alpha H^2+\beta\dot H
\right),
\label{rho_RHDE}
\ee
where $\alpha$ and $\beta$ are dimensionless constants. The $\dot H$ dependence directly links the holographic dark-energy density to the local geometric evolution of the Universe \cite{rodriguez2026interacting}. We allow for a linear interaction between cold dark matter and holographic dark energy through $Q=3Hb\rho_x$, where $b$ denotes the interaction parameter. The corresponding continuity equations are
\begin{equation}
\dot{\rho}_m+3H\rho_m=Q,
\qquad
\dot{\rho}_x+3H(1+w_x)\rho_x=-Q,
\label{continuity}
\end{equation}
where $\rho_m$ denotes the cold dark matter density and
$w_x=p_x/\rho_x$ is the equation-of-state parameter of the holographic dark-energy component. The cosmological dynamics is modified by the higher-order GUP corrections discussed above, whose corresponding modified Friedmann equations are given by Eqs.~(\ref{Fried_eq2}) and (\ref{fried_equ1}). From this point onward, we restrict our analysis to the spatially flat case, $k=0$. Therefore, the modified Friedmann equations read
\begin{equation}
(1+4\zeta H^2)\dot H
=
-4\pi(\rho_m+\rho_x+p_x),
\label{Friedmann1_flat}
\end{equation}
\begin{equation}
H^2+2\zeta H^4
=
\frac{8\pi}{3}(\rho_m+\rho_x).
\label{Friedmann2_flat}
\end{equation}
Using $p_x=w_x\rho_x$ and Eq.~(\ref{rho_RHDE}), these equations become
\begin{equation}
\dot H
=
-\frac{4\pi}{(1+4\zeta H^2)}
\left[
\rho_m+
3(1+w_x)
\left(
\alpha H^2+\beta\dot H
\right)
\right],
\label{Friedmann1_IRHDE}
\end{equation}
\begin{equation}
H^2+2\zeta H^4
=
\frac{8\pi}{3}
\left[
\rho_m+
3\left(
\alpha H^2+\beta\dot H
\right)
\right].
\label{Friedmann2_IRHDE}
\end{equation}
Equivalently, solving for the cold dark matter density, the two Friedmann equations can be written as
\begin{equation}
\begin{aligned}
(1+4\zeta H^2)\dot H
&+12\pi(1+w_x)(\alpha H^2+\beta\dot H)\\
&=-4\pi\rho_m .
\end{aligned}
\label{Friedmann1_final}
\end{equation}
\begin{equation}
3\left(
\alpha H^2+\beta\dot H
\right)
-
\frac{3}{8\pi}
\left(
H^2+2\zeta H^4
\right)
=
-\rho_m.
\label{Friedmann2_final}
\end{equation}

\section{Thermodynamics of the Apparent Horizon}
\label{thermo sec}
In ordinary thermodynamics, a fundamental relation specifies a thermodynamic state function in terms of the independent thermodynamic variables of the system. Following the framework developed in \cite{romero2026quasi}, we identify the energy contained in the dark matter sector within the apparent horizon $R_A$ with the thermodynamic internal energy
\begin{equation}
U\equiv \rho_m V\big|_{R_A},
\qquad
V=\frac{4\pi}{3}R_A^3,
\label{U_definition}
\end{equation}
where $V$ is the volume enclosed by the apparent horizon. For the spatially flat FLRW geometry, the apparent horizon is simply $R_A=1/H $ \cite{cai2005first,cai2009generalized}. Using Eq.~(\ref{Friedmann2_final}), together with $H=1/R_A$, we obtain
\begin{equation}
U=
\left(
\frac{1}{2}-4\pi\alpha
\right)R_A
+
\frac{\zeta}{R_A}
-
4\pi\beta R_A^3\dot H.
\label{U_RA_Hdot}
\end{equation}
In the limit in which $\alpha,\beta\rightarrow0$, Eq.~\eqref{U_RA_Hdot} reduces to the GUP-corrected internal energy obtained in our previous work \cite{romero2026quasi}. Furthermore, the first modified Friedmann equation, Eq.~\eqref{Friedmann1_IRHDE}, can be used to eliminate $\dot H$ in favor of $R_A$ and the model parameters
\begin{equation}
\dot H
=
-\frac{3H^2}{2}
\frac{
1+2\zeta H^2+8\pi\alpha w_x
}{
1+4\zeta H^2+12\pi\beta w_x
}.
\label{Hdot_H}
\end{equation}
In the case $\alpha,\beta,\zeta\rightarrow0$, the system reduces to a pressureless matter-dominated FLRW universe, for which the standard relation $\dot H=-3H^2/2$ is recovered. Substituting Eq.~(\ref{Hdot_H}) into Eq.~(\ref{U_RA_Hdot}), we obtain the internal energy as a function of $R_A$ and the IRHDE-GUP parameters
\begin{equation}
\begin{aligned}
U={}&
\left(\frac{1}{2}-4\pi\alpha\right)R_A
+\frac{\zeta}{R_A}
\\
&+6\pi\beta R_A
\left(
\frac{
R_A^2(1+8\pi\alpha w_x)+2\zeta
}{
R_A^2(1+12\pi\beta w_x)+4\zeta
}
\right).
\end{aligned}
\label{U_RA}
\end{equation}
In general, Eq.~\eqref{U_RA} cannot be analytically inverted to express the
apparent-horizon radius in terms of the extensive thermodynamic variables.
Since the parameter $\beta$, which controls the $\dot{H}$ contribution to
the Ricci-type holographic dark-energy density, enters nonlinearly in this
relation, we treat it perturbatively while retaining the dependence on
$\alpha$, $\zeta$, and $w_x$.

\subsection{Perturbative Fundamental Relation}
\begin{figure*}[t]
    \centering
    \includegraphics[width=\textwidth]{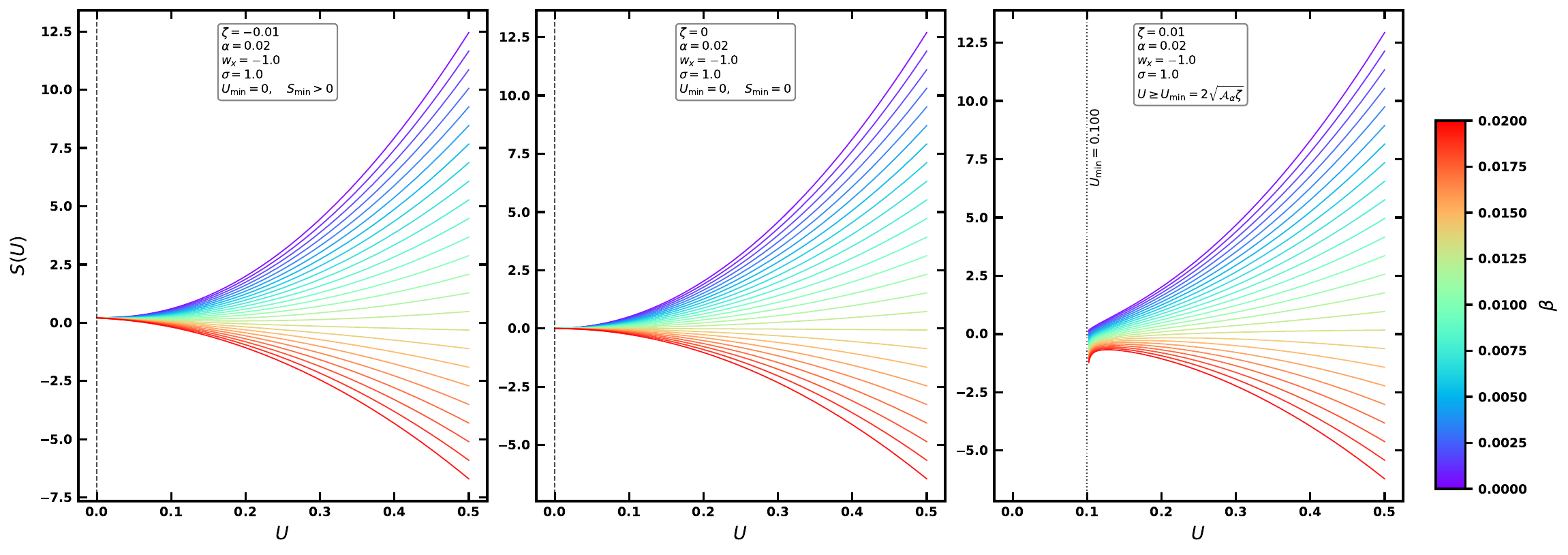}
\caption{Entropy profiles for different values of $\zeta$, with fixed $w_x=-1$, $\sigma=1$, and $\alpha=0.02$. The left, central, and right panels correspond to $\zeta<0$, $\zeta=0$, and $\zeta>0$, respectively, with $\beta$ varying in each case. All three panels correspond to $\alpha<\alpha_c$, where $\alpha_c=1/(8\pi)$, ensuring that $\mathcal{A}_{\alpha}>0$.}
    \label{fig:fundamental_profiles}
\end{figure*}
\begin{figure*}[t]
    \centering
    \begin{minipage}{0.98\textwidth}
        \centering
        \includegraphics[width=\linewidth]
        {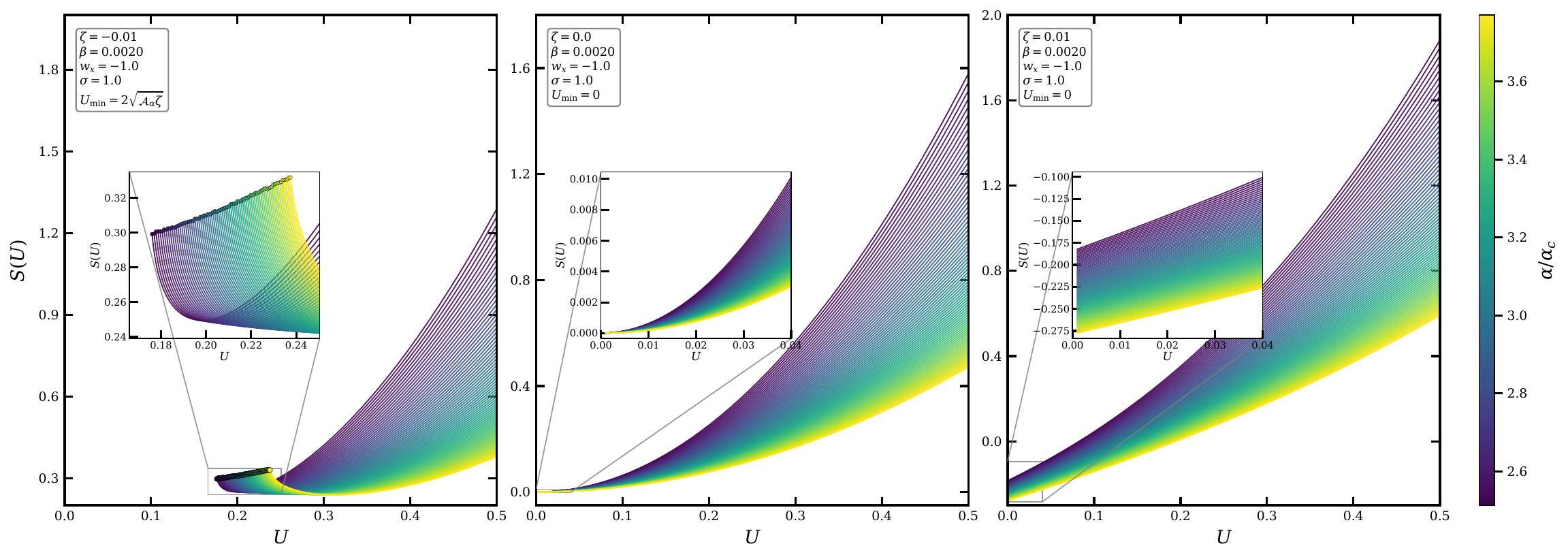}
      
    \end{minipage}

    \vspace{0.3cm}

    \begin{minipage}{0.98\textwidth}
        \centering
        \includegraphics[width=\linewidth]
        {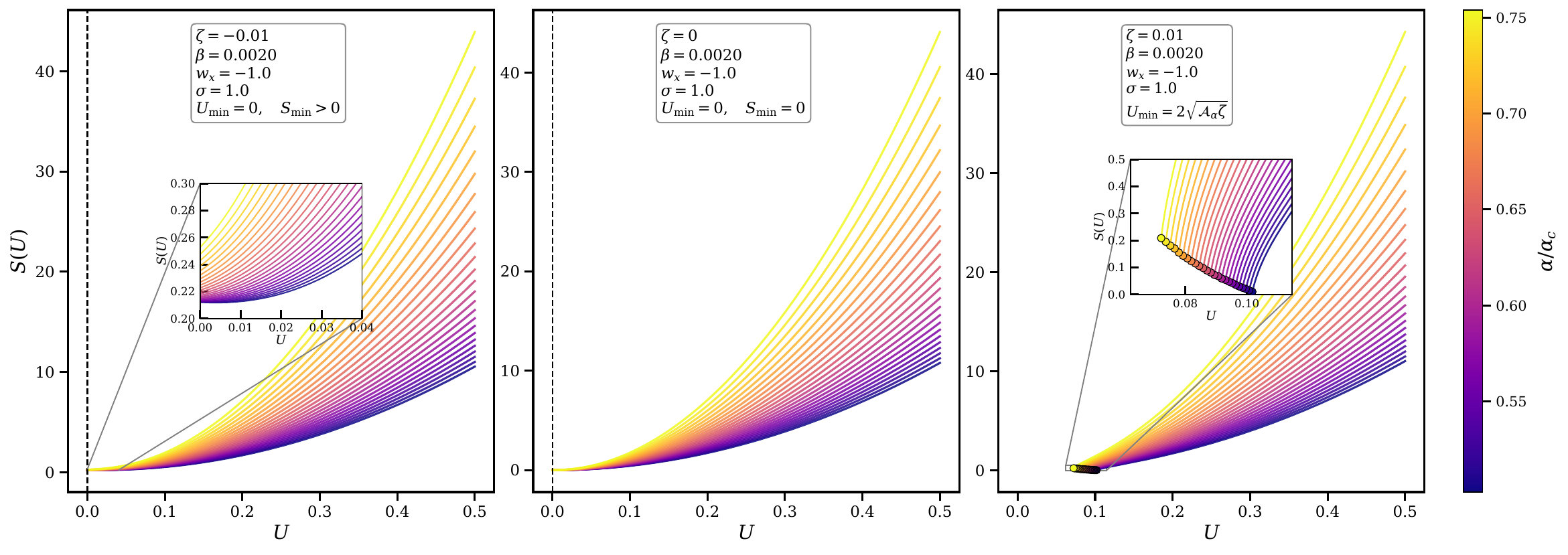}
      
    \end{minipage}
  \caption{Entropy profiles  for different values of  $\zeta$, with fixed $w_x=-1$, $\sigma=1$, and $\beta=0.002$. The critical value is $\alpha_c=1/(8\pi)$. In all cases, the left, central, and right panels correspond to $\zeta<0$, $\zeta=0$, and $\zeta>0$, respectively. The top and bottom rows show the results for $\alpha>\alpha_c$ and $\alpha<\alpha_c$, respectively, with $\alpha$ varying in each case.}
    \label{fig:entropy_profiles_alpha}
\end{figure*}
Since Eq.~\eqref{U_RA} cannot be inverted analytically in a simple closed
form, we expand the internal energy perturbatively in $\beta$,
\begin{equation}
U(R_A)
=
U_0(R_A)
+
\beta U_1(R_A)
+
\mathcal{O}(\beta^2),
\label{U_beta_expansion}
\end{equation}
where
\begin{equation}
\mathcal{A}_{\alpha}
\equiv
\frac{1}{2}-4\pi\alpha,
\qquad
U_0(R_A)
=
\mathcal{A}_{\alpha}R_A
+
\frac{\zeta}{R_A},
\label{U0}
\end{equation}
and
\begin{equation}
U_1(R_A)
=
6\pi R_A
\frac{
R_A^2(1+8\pi\alpha w_x)+2\zeta
}{
R_A^2+4\zeta
}.
\label{U1}
\end{equation}
We write the inverse relation as
\begin{equation}
R_A(U)
=
R_0(U)
+
\beta R_1(U)
+
\mathcal{O}(\beta^2).
\label{RA_pert}
\end{equation}
At zeroth order,
\begin{equation}
U=
\mathcal{A}_{\alpha}R_0+\frac{\zeta}{R_0},
\end{equation}
whose physical branch is
\begin{equation}
R_0(U)
=
\frac{U+\sqrt{\Delta}}{2\mathcal{A}_{\alpha}},
\qquad
\Delta
=
U^2-4\mathcal{A}_{\alpha}\zeta.
\label{R0}
\end{equation}
At first order,
\begin{equation}
\begin{aligned}
R_1(U)
&=-\frac{U_1(R_0)}{U_0'(R_0)}
\\[2mm]
&=-\frac{6\pi R_0^2}
{(R_0^2+4\zeta)\sqrt{\Delta}}
\left[
R_0^2(1+8\pi\alpha w_x)+2\zeta
\right].
\end{aligned}
\label{R1}
\end{equation}
Thus, substituting Eq.~\eqref{R1} into Eq.~\eqref{RA_pert}, we obtain
\begin{equation}
\begin{aligned}
R_A(U)={}&R_0(U)
-\frac{6\pi\beta R_0^2}
{(R_0^2+4\zeta)\sqrt{\Delta}}\\
&\times\left[R_0^2(1+8\pi\alpha w_x)+2\zeta\right]
+\mathcal{O}(\beta^2).
\end{aligned}
\label{RA_final_pert}
\end{equation}
Using the GUP-corrected entropy of the apparent horizon given in
Eq.~\eqref{SGUP}, together with Eqs.~\eqref{R0}--\eqref{RA_final_pert},
we obtain the following perturbative expression for the
gravitational entropy of the horizon
\begin{equation}
\begin{aligned}
S
={}&\pi R_0^2
+4\pi\zeta\ln\left(
\frac{4\pi R_0^2}{\sigma}
\right)
\\[2mm]
&-\frac{12\pi^2\beta R_0}
{\sqrt{\Delta}}
\left[
R_0^2(1+8\pi\alpha w_x)+2\zeta
\right]
+\mathcal{O}(\beta^2).
\end{aligned}
\raisetag{1.5\baselineskip}
\label{fundamental_pert}
\end{equation}
Eq.~\eqref{fundamental_pert} provides the perturbative fundamental
relation used below to analyze the thermodynamic properties of the
apparent horizon. The physical domain is determined by the reality condition in
Eq.~\eqref{R0}, namely $\Delta\geq0$. We define the critical value
$\alpha_c$ as the value of $\alpha$ at which the solution changes
branch as a function of $\zeta$. This critical value is given by
\begin{equation}
\alpha_c\equiv\frac{1}{8\pi}\simeq0.0398.
\end{equation}
For comparison, the observational analysis of \cite{rodriguez2026interacting}
reported $\alpha=0.901$, $0.828$, and $0.943$ for their three interaction
models, respectively, all satisfying $\alpha>\alpha_c$ and hence
$\mathcal{A}_{\alpha}<0$. The thermodynamic sectors associated with the minimum internal
energy are summarized in Table~\ref{tab:minima}. A nonzero
lower bound exists only when $\mathcal{A}_{\alpha}\zeta>0$.
Thus, the minimum internal energy is determined entirely by
the combination of $\alpha$ and $\zeta$, and is independent
of the parameter $\beta$. For $\alpha<\alpha_c$, Fig.~\ref{fig:fundamental_profiles} shows
that a nonzero lower bound in the internal energy appears for
$\zeta>0$, whereas the profiles extend to $U=0$ for $\zeta\leq0$.
The variation of $\beta$ modifies the shape of the entropy profiles
without changing the location of the minimum-energy boundary. Sufficiently large values of $\beta$ lead to negative
horizon entropy, indicating a breakdown of the perturbative
description in Eq.~\eqref{fundamental_pert} beyond its regime of
validity.
\begin{table}[ht]
\centering
\caption{Minimum internal energy in different parameter sectors, determined by the combination of the GUP parameter $\zeta$ and the coupling $\alpha$.}
\label{tab:minima}
\renewcommand{\arraystretch}{1.6}
\setlength{\tabcolsep}{12pt}
\begin{tabular}{c c c}
\hline
$\alpha$ & $\mathcal{A}_{\alpha}$ & $U_{\min}$ \\
\hline
$\alpha<\alpha_c$ & $>0$ &
$\displaystyle
\begin{cases}
2\sqrt{\mathcal{A}_{\alpha}\zeta}, & \zeta>0,\\
0, & \zeta\leq0
\end{cases}$ \\[8pt]
$\alpha=\alpha_c$ & $=0$ & $0$ \\[8pt]
$\alpha>\alpha_c$ & $<0$ &
$\displaystyle
\begin{cases}
2\sqrt{|\mathcal{A}_{\alpha}\zeta|}, & \zeta<0,\\
0, & \zeta\geq0
\end{cases}$ \\
\hline
\end{tabular}
\end{table}
Moreover, Fig.~\ref{fig:entropy_profiles_alpha} illustrates the effect of the
coupling $\alpha$, associated with the $H^2$ contribution to the
IRHDE density in Eq.~(\ref{rho_RHDE}), on the gravitational entropy of the apparent horizon.
A clear change in the entropy profiles occurs as $\alpha$ crosses
the critical value $\alpha_c$, modifying the behavior associated
with the different signs of the GUP parameter $\zeta$. This shows
that the coupling between the Hubble scale and the holographic
dark-energy sector has a direct impact on horizon thermodynamics.
Interestingly, the resulting entropy profiles provide a
phenomenological means of distinguishing the effects of positive
and negative GUP deformations, offering a way to constrain the
sign of $\zeta$, which is not fixed from first principles.
\subsection{Thermodynamic and Kodama--Hayward Temperatures}
\begin{figure*}[t]
    \centering
    \begin{minipage}{0.98\textwidth}
        \centering
        \includegraphics[width=\textwidth]
        {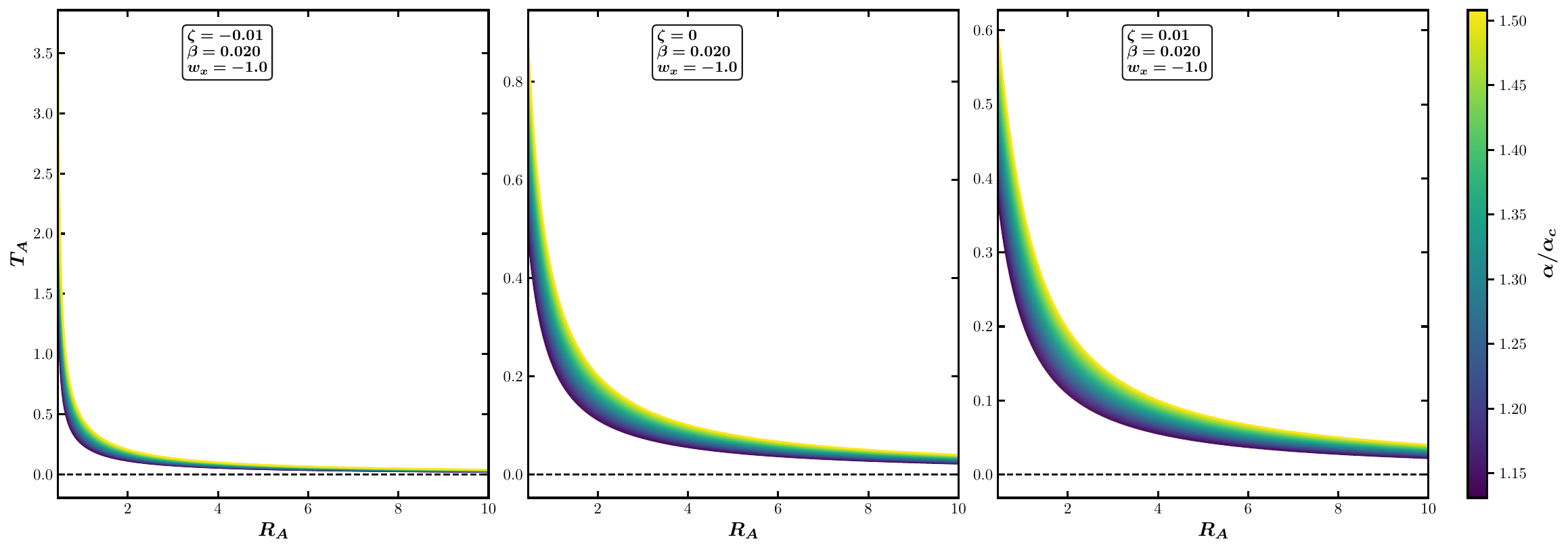}
    \end{minipage} 

    \vspace{0.3cm}

    \begin{minipage}{0.98\textwidth}
        \centering
        \includegraphics[width=\textwidth]
        {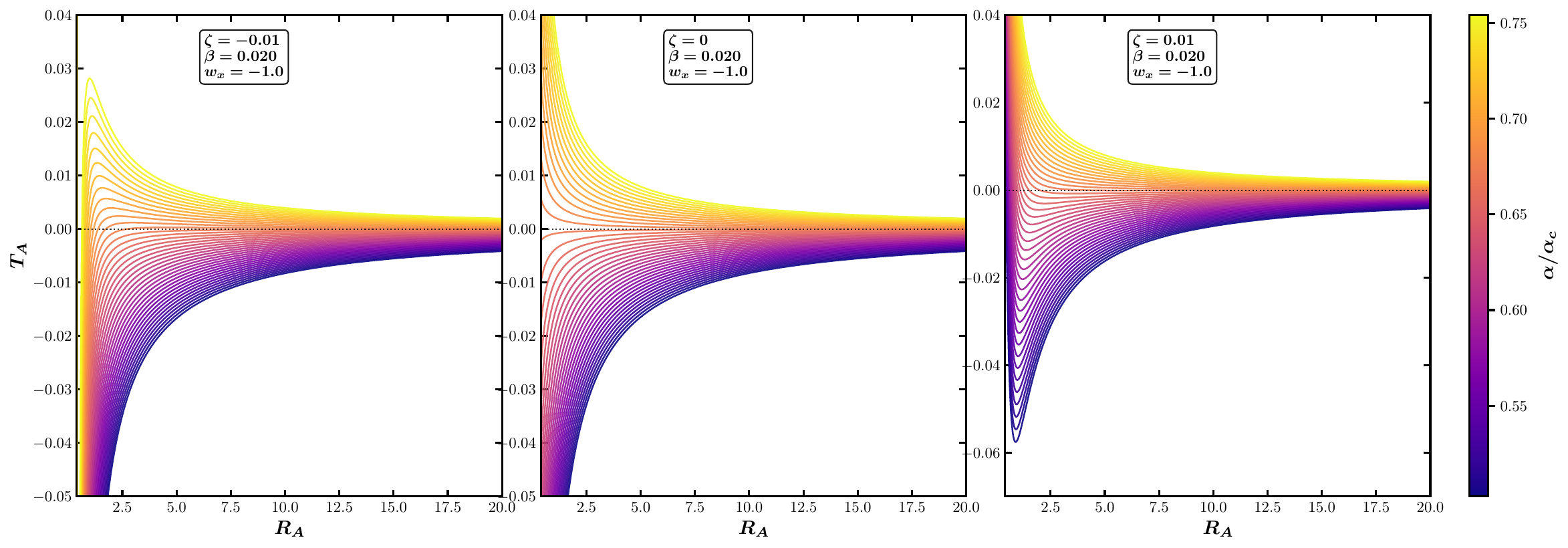}
    \end{minipage}

    \caption{Kodama--Hayward temperature $T_A$ as a function of the apparent horizon radius $R_A$ for fixed $\beta=0.02$ and $w_x=-1$. The left, central, and right panels correspond to $\zeta=-0.01$, $\zeta=0$, and $\zeta=0.01$, respectively. The top and bottom rows show the results for $\alpha>\alpha_c$ and $\alpha<\alpha_c$, respectively, with $\alpha_c=1/(8\pi)$.}
    \label{fig:Kodama_Hayward_TA_alpha}
\end{figure*}
As discussed in Ref.~\cite{romero2026quasi}, the apparent horizon admits two complementary notions of temperature. The geometric temperature $T_A$, associated with the Kodama--Hayward surface gravity defined in Eq.~\eqref{surf_horizon}, enters the unified first law, Eq.~\eqref{FirstLaw}, and is employed in deriving the modified Friedmann equations, Eqs.~\eqref{Friedmann1_final}--\eqref{Friedmann2_final}. However, it should not be identified with the thermodynamic temperature of the horizon. The latter is defined from the quasi-homogeneous fundamental relation, Eq.~\eqref{fundamental_pert}, and obeys the corresponding scaling relations and Euler identity. A detailed discussion of this thermodynamic framework can be found in Ref.~\cite{romero2026quasi}.
For a spatially flat FLRW universe, the Kodama--Hayward temperature, given by Eq.~\eqref{surf_horizon}, can be expressed in terms of the apparent-horizon radius using $R_A=H^{-1}$. Substituting the evolution equation for $\dot H$, Eq.~\eqref{Hdot_H}, yields
\begin{equation}
\begin{aligned}
T_A={}&\frac{1}{2\pi R_A}
\Bigg[
1-\frac{3}{4}
\frac{
R_A^2(1+8\pi\alpha w_x)+2\zeta
}{
R_A^2(1+12\pi\beta w_x)+4\zeta
}
\Bigg].
\end{aligned}
\label{T_KH}
\end{equation}
The geometric temperature is shown in Fig.~\ref{fig:Kodama_Hayward_TA_alpha}, where we adopt $w_x=-1$. As argued in Refs.~\cite{romero2026quasi,sanchez2023thermodynamics,sanchez2025thermodynamics}, this choice is required for consistency with the scaling thermodynamic framework, in which the apparent horizon behaves as an effective dark-energy-like cosmological fluid. For $\alpha>\alpha_c$ (top row) of Fig.~\ref{fig:Kodama_Hayward_TA_alpha}, $T_A$ exhibits the typical monotonic behavior characteristic of FLRW cosmology in pure Einstein gravity \cite{cai2005first,cai2007unified,abdusattar2023phase}, closely resembling the temperature profile of a Schwarzschild black hole. In contrast, for $\alpha<\alpha_c$ (bottom row), a local maximum develops for negative values of the GUP parameter $\zeta$, suggesting the possibility of cosmological phase transitions \cite{feng2024phase,cai2008corrected}. Moreover, negative values of $T_A$ emerge in the $\alpha<\alpha_c$ regime, reflecting a negative Kodama--Hayward surface gravity. As discussed in Refs.~\cite{saavedra2025thermodynamic,rivadeneira2026cosmological}, the sign of the surface gravity is related to the causal nature of cosmological horizons. 
From a thermodynamic perspective, the GUP parameter must also be treated as a thermodynamic variable to preserve the Euler scaling relations in the extended framework \cite{romero2026quasi}. The thermodynamic temperature is then obtained from the fundamental relation as
\begin{equation}
T\equiv\left(\frac{\partial U}{\partial S}\right)_{\zeta}
=\frac{dU/dR_A}{dS/dR_A}.
\label{T_thermodynamic}
\end{equation}
Using Eqs.~\eqref{U_RA} and \eqref{fundamental_pert}, and
retaining terms up to first order in $\beta$, we obtain the
thermodynamic temperature as a function of the internal energy. To express it compactly, we introduce 
\begin{equation}
\begin{aligned}
\mathcal F(R_0)=&
\widetilde w_x R_0^4
+(12\widetilde w_x-2)\zeta R_0^2
+8\zeta^2,\\[2mm]
\mathcal G(R_0)=&
-\mathcal A_\alpha R_0^4
+(4\mathcal A_\alpha+3)\zeta R_0^2
+4\zeta^2.
\end{aligned}
\label{FG_functions}
\end{equation}

\begin{figure*}[t]
    \centering
    \begin{minipage}{0.98\textwidth}
        \centering
        \includegraphics[width=\textwidth]
        {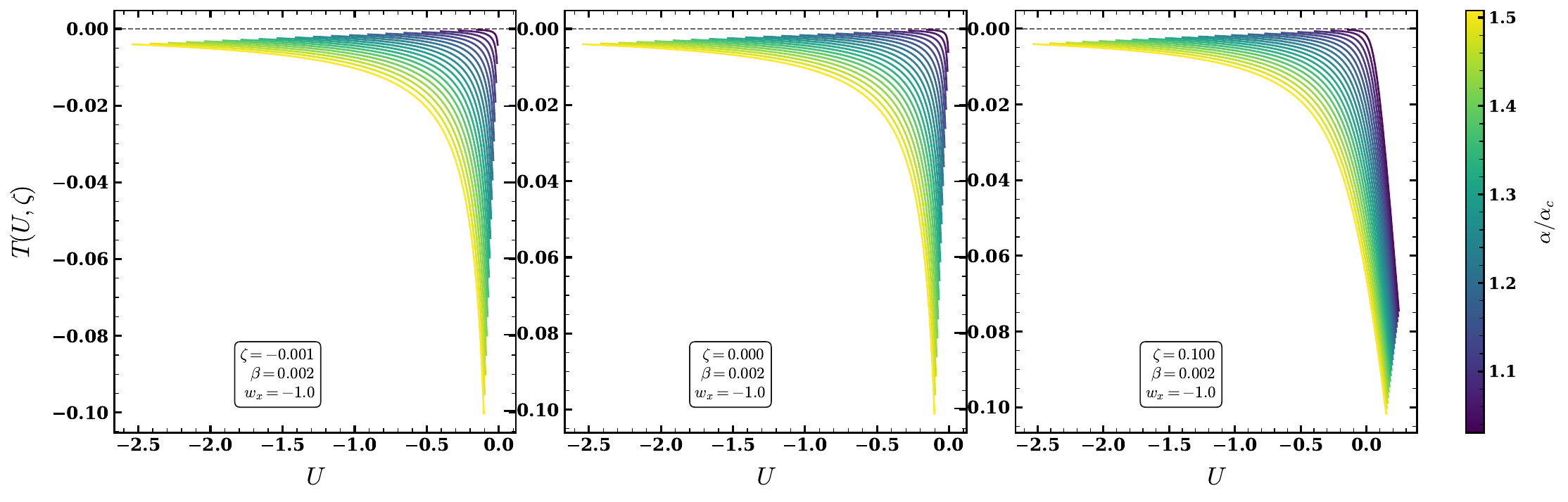}
    \end{minipage}

    \vspace{0.3cm}

    \begin{minipage}{0.98\textwidth}
        \centering
        \includegraphics[width=\textwidth]
        {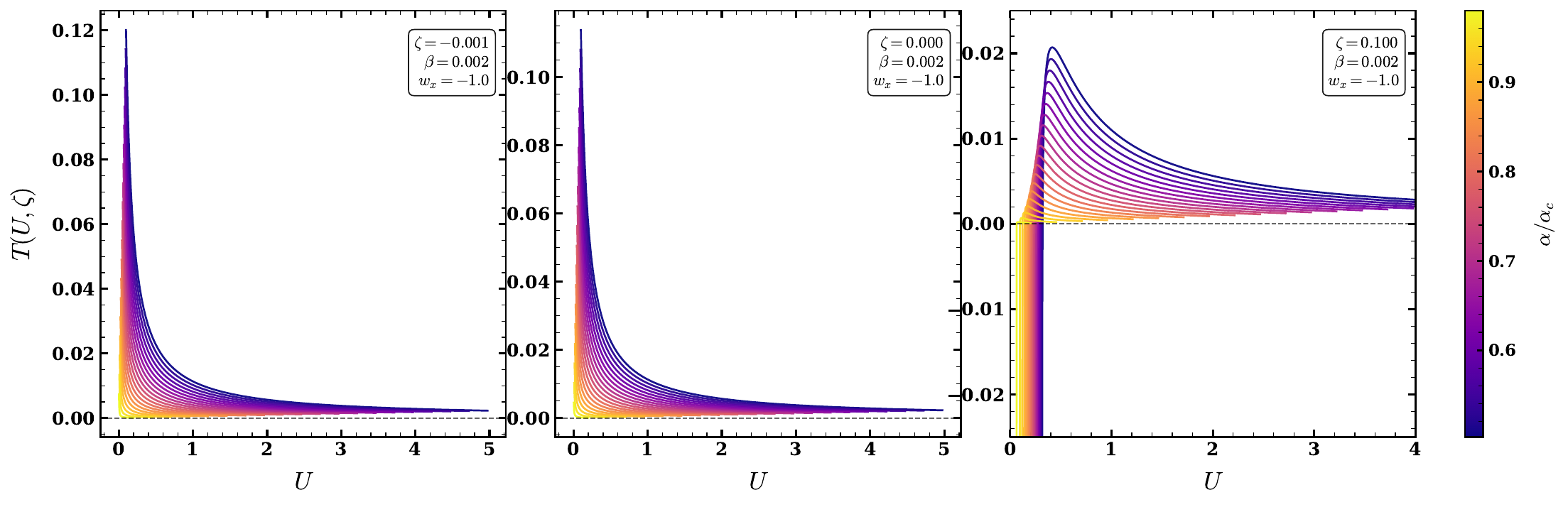}
    \end{minipage}

    \caption{Thermodynamic temperature $T(U,\zeta)$ as a function of the internal energy $U$ for fixed $\beta=0.002$ and $w_x=-1$. The left, central, and right panels correspond to $\zeta=-0.001$, $\zeta=0$, and $\zeta=0.10$, respectively. The top and bottom rows show the results for $\alpha>\alpha_c$ and $\alpha<\alpha_c$, respectively, with $\alpha_c=1/(8\pi)$.}
    \label{fig:thermodynamic_temperature_alpha}
\end{figure*}

The resulting temperature reads
\begin{equation}
\begin{split}
T(U,\zeta)={}&
\frac{R_0}{2\pi(R_0^2+4\zeta)}
\left(\mathcal A_\alpha-\frac{\zeta}{R_0^2}\right)
\\
&+\frac{3\beta}{(R_0^2+4\zeta)^3}
\left[
R_0\mathcal F(R_0)
-\frac{\widetilde w_x R_0^2+2\zeta}
{\sqrt{\Delta}}\mathcal G(R_0)
\right]
\\
&+\mathcal O(\beta^2).
\end{split}
\label{T_U}
\end{equation}
where $R_0(U)$ and
$\Delta$ are given in
Eq.~\eqref{R0}. Here,
$\widetilde w_x\equiv1+8\pi\alpha w_x$, while
$\mathcal A_\alpha$ is defined in Eq.~\eqref{U0}. Furthermore, as a consistency check, in the non-interacting limit,
setting $\alpha=0$ and $\beta=0$ while keeping $\zeta\neq0$, we obtain
$\mathcal A_\alpha=1/2$, Eq.~\eqref{T_U} reduces to
\begin{equation}
T(U,\zeta)=
\frac{\sqrt{U^2-2\zeta}}
{4\pi\left[\zeta+U\left(U+\sqrt{U^2-2\zeta}\right)\right]},
\end{equation}
which coincides with the thermodynamic temperature obtained
in the pure GUP framework \cite{romero2026quasi}. Finally, Fig.~\ref{fig:thermodynamic_temperature_alpha} illustrates the thermodynamic temperature at first order in $\beta$. For $\alpha>\alpha_c$ (top row), we find $T<0$ throughout the parameter range considered, indicating that this regime is associated with nonphysical thermodynamic states at the apparent horizon, independently of the sign of $\zeta$. For $\alpha<\alpha_c$ (bottom row), we recover the behavior reported in Ref.~\cite{romero2026quasi}: a local maximum in the temperature emerges only for $\zeta>0$. This maximum signals the onset of a spinodal instability, beyond which local thermodynamic equilibrium is lost.

\section{Cosmological dynamics and stability}
\label{sec:gup-dynamics}
The Ricci prescription of Gao et al.~\cite{Gao2009Ricci} and the local cutoff proposed by Granda and Oliveros~\cite{Granda2008Cutoff} provide the theoretical background for the holographic dark energy model considered here. In flat FLRW, the Ricci curvature is proportional to $\dot H+2H^2$, so the strict Ricci case corresponds to $A=2B$ in the normalization introduced below, whereas independent coefficients of $H^2$ and $\dot H$ recover the more general Granda--Oliveros prescription. Interacting Ricci-scale models have been studied with couplings designed to control the dark-sector density ratio~\cite{Duran2011Ricci} and with energy transfers proportional to $H$ times a dark-sector density~\cite{Fu2012Ricci}. Modified Ricci cutoffs have also been explored in the presence of nonlinear interactions~\cite{Chimento2011Ricci}. Here, we adopt the $Q\propto H\rho_x$ interaction considered in Ref.~\cite{rodriguez2026interacting}. Since the transfer term enters with a positive sign in the matter continuity equation in Eq.~\eqref{continuity}, the coupling $b$ has the opposite sign to the corresponding coefficient in the $\Gamma$ convention of that reference. Thus, $b>0$ describes energy transfer from dark energy to dark matter, with consequences for the positivity of the energy densities and the late-time cosmological evolution~\cite{CalderaCabral2009Dynamics,Wang2024Interactions}.

On the gravitational side, logarithmic entropy corrections can generate quartic terms in the Friedmann constraint~\cite{cai2008corrected}, while the accessible density range depends on the underlying entropy prescription~\cite{Awad2014Minimal}. Here, we adopt the quartic equations of Sec.~\ref{sec FLRW equations} and formulate the resulting cosmological dynamics as an autonomous system. We then analyze its critical points, stability, and expansion history, focusing on the effects of higher-order GUP corrections and the recovery of the Einstein-gravity limit.

\subsection{Evolution of the Hubble parameter}
We consider the expanding, spatially flat solutions of Eqs.~\eqref{rho_RHDE}--\eqref{Friedmann2_flat}, with constant $\zeta$, pressureless dark matter and $Q=3Hb\rho_x$. The dark-energy pressure follows from the acceleration equation, so imposing a prescribed $w_x$ would restrict the flow. To retain the normalization of Eq.~\eqref{rho_RHDE}, set $A=8\pi\alpha$ and $B=8\pi\beta$. The symbols $A$ and $B$ in this section denote the density coefficients. With $N=\ln(a/a_0)$ and a prime denoting $d/dN$, introduce
\begin{equation}
\begin{aligned}
m&=\frac{8\pi\rho_m}{3H^2},
\qquad
u=2\zeta H^2,
\\[2mm]
X&=\frac{8\pi\rho_x}{3H^2}=1+u-m,
\qquad
s=\frac{H'}{H}=\frac{X-A}{B}.
\end{aligned}
\end{equation}
Here and below the two-dimensional formulation assumes $B\ne0$. The density fractions relative to the material total are $m/(1+u)$ and $X/(1+u)$. Differentiating $m$ and $u$ and substituting the matter balance gives the closed system
\begin{align}
 m'&=-(3+2s)m+3bX,& u'&=2us.\label{eq:gupflow}
\end{align}
For $u_0\ne0$, $H/H_0=\sqrt{u/u_0}$, while on the Einstein subsystem one integrates $H'/H=s$. Redshift follows from $1+z=e^{-N}$. The sign of $u$ is invariant. Nonnegative material densities require $u\ge-1$ and $0\le m\le1+u$. At $m=0$ the inward derivative is $3bX$. At $X=0$ one has $X'=3(1+u)-2A(1+2u)/B$. Its sign can vary along that boundary, so the nonnegative density region need not be invariant. This test implements the physical density restrictions emphasized in interacting dark-energy models~\cite{CalderaCabral2009Dynamics}.
For $\zeta<0$ the branch continuously connected to Einstein gravity has $-1/2<u<0$. To see this, write $y=H^2$. The total density is $(3/8\pi)(y+2\zeta y^2)$, whose derivative with respect to $y$ is $(3/8\pi)(1+2u)$. The two algebraic branches meet at $u=-1/2$, where $y=-1/(4\zeta)$ and the density has its maximum $\rho_{\max}=-3/(64\pi\zeta)$. Equation~\eqref{eq:gupflow} remains regular there for finite $m$ and $B\ne0$ because the holographic density determines $\dot H$ through Eq.~\eqref{rho_RHDE}. This algebraic turning point occurs at finite $H>0$. Our negative-$\zeta$ benchmark is restricted to the Einstein-connected branch and is terminated if it leaves the positive-density region first.
\subsection{Deceleration and equations of state}
The kinematic observables and the material equation of state are
\begin{align}
 q&=-1-s, \quad  w_x X=-(1+u)-\tfrac23(1+2u)s,\\[2mm]
 w_{\rm eff}^{\rm geom}&=-1-2s/3, \qquad
 w_{\rm fluid}=w_xX/(1+u).
\end{align}
At fixed $\zeta$, $u$ coincides with $\epsilon_{\rm GUP}$ in the flat background. The pressure in the second line follows from the acceleration equation. Differentiating the Friedmann constraint and using the matter equation reproduces the dark-energy balance with this pressure. At $X=0$ the product $w_xX=8\pi p_x/(3H^2)$ can remain finite even though $w_x$ becomes undefined.
The acceleration boundary is $X=A-B$. Expansion accelerates for $s>-1$ and superaccelerates for $s>0$. For positive total material density, $w_{\rm fluid}+1=(1+2u)(w_{\rm eff}^{\rm geom}+1)/(1+u)$. On the Einstein-connected branch both diagnostics therefore cross $-1$ together when $s$ changes sign. The value of $w_x$ depends separately on the matter abundance. For example, at $s=0$ and $X=A>0$, $w_x=-(1+u)/A$ and reaches $-1$ only if $m=0$. Thus the crossing of $q=-1$ is a kinematic statement about the expansion. Constraints on a phantom crossing obtained for a specific scalar-field Lagrangian~\cite{Vikman2005Phantom} require additional assumptions about the degrees of freedom and their perturbations to be applied here.

\subsection{Critical points and their stability}
We use the local stability criteria for autonomous cosmological systems reviewed in Ref.~\cite{bahamonde2018dynamical}. Phase-space studies with interacting holographic fluids show how the choice of cutoff and interaction changes the critical sets~\cite{Mahata2015Dynamics}. Related applications to interacting vector and scalar--torsion models illustrate the need to check whether physical trajectories can connect candidate cosmological epochs~\cite{RBVector2024,RBScalar2025}. Here the additional direction has the specific interpretation $u=2\zeta H^2$. Its eigenvalue gives the linear evolution of the normalized deformation about the Einstein boundary.
Since $u'=0$ requires $u=0$ or $s=0$, there are two families of finite equilibria. Define $K=3(1+b)+2(1-A)/B$, $D=K^2-24b/B$. On the invariant boundary $u=0$ the matter equation reduces to $F(m)=2m^2/B-Km+3b$. Its real roots are
\begin{equation}
 m_\pm=\tfrac B4(K\pm\sqrt D),\qquad s_\pm=(1-A-m_\pm)/B.
\end{equation}
Each root requires $D\ge0$ and $0\le m_\pm\le1$. For fixed nonzero $\zeta$ the boundary describes the $H\to0$ limit; at $\zeta=0$ it describes exact constant-fraction solutions. A boundary equilibrium with $s>0$ repels transverse perturbations in forward time. For $s\ne0$, the constant-$s$ reconstruction gives $H^{-1}(t)=H^{-1}(t_i)-s(t-t_i)$ on the exact Einstein solution.
The interior solution $P_{\rm dS}$ satisfies $X=A$, $m=bA$ and $u_d=(1+b)A-1$. It exists at positive $H_d^2=u_d/(2\zeta)$ when $u_d/\zeta>0$, $A\ge0$ and $bA\ge0$. The Einstein-connected negative branch additionally requires $-1/2<u_d<0$. Its material fractions are $b/(1+b)$ and $1/(1+b)$ for positive total density. The matter created by the interaction balances dilution, giving $w_x=-(1+b)$ for $A>0$ although the total pressure is exactly minus the total density. Stationary density ratios are familiar in interacting holographic models with Hubble and Ricci cutoffs~\cite{Pavon2005Coincidence,Duran2011Ricci}. Here the ratio $\rho_m/\rho_x=b$ follows from the balance $3H_d\rho_m=Q$ at finite constant $H_d$ and does not hold along a generic trajectory. Its existence alone places no constraint on the duration of a preceding matter epoch.
In coordinates $(m,u)$ the Jacobian reads
\begin{equation}
 J=\begin{pmatrix}
 -3(1+b)-2s+2m/B & 3b-2m/B\\
 -2u/B & 2s+2u/B
 \end{pmatrix}.
\end{equation}
\begin{table}[ht]\centering\caption{Finite critical points for $B\ne0$. The eigenvalues are ordered as tangent and transverse to $u=0$ for the boundary solutions.}\label{tab:gup-points}
\resizebox{\columnwidth}{!}{\begin{tabular}{|l|l|l|l|}\hline
Point & $(m,u)$ & $q$ & Eigenvalues  \\  \hline
$P_\pm$ & $(m_\pm,0)$ & $-1-s_\pm$ & $\pm\sqrt D,\ 2s_\pm$\\
$P_{\rm dS}$ & $(bA,u_d)$ & $-1$ & $(T\pm\sqrt{T^2-4L})/2$\\ \hline
\end{tabular}}
\end{table}
Table~\ref{tab:gup-points} separates the two eigenvalues of each boundary solution. The eigenvalue $\pm\sqrt D$ describes a redistribution of the normalized dark-sector densities along $u=0$. The eigenvalue $2s_\pm$ follows independently by linearizing $u'=2us$ about that boundary. For the interior solution, the corresponding trace and determinant are $T=-3(1+b)+2(bA+u_d)/B$ and $L=-6u_d/B$. Thus $P_-$ is a sink for $D>0$, $s_-<0$, and a saddle for $s_->0$; $P_+$ is a saddle for $s_+<0$ and a source for $s_+>0$. On the exact Einstein subsystem only the first eigenvalue is relevant. An exact dust point requires $m=1$, $A=3B/2$; in general the larger matter fraction describes a scaling epoch. For $P_{\rm dS}$, $L<0$ gives a saddle. When $L>0$, $T<0$ gives a sink and $T>0$ a source, with a focus for $T^2<4L$ and a node for $T^2\ge4L$. These are local statements on the expanding background. In particular, $u_d$ and $\zeta$ have the same sign whenever the point exists. For $B>0$, $P_{\rm dS}$ is therefore always a saddle on the positive-deformation branch. On the Einstein-connected negative branch, $L>0$ and a sink requires $2(bA+u_d)<3B(1+b)$. The determinant changes sign if $B$ changes sign, so the branch selection for a sink must be made using the actual sign of $B$.

The nonhyperbolic cases require higher-order terms in the flow~\cite{bahamonde2018dynamical}. At $D=0$ the boundary flow is exactly $2(m-m_*)^2/B$, hence the double root attracts from one side along that boundary. At $u_d=0$ the de Sitter point meets a boundary root. If $t_0=-3(1+b)+2bA/B\ne0$, the center manifold has $m=bA-(3b-2bA/B)u/t_0+O(u^2)$, giving $u'=-6u^2/(Bt_0)+O(u^3)$. The sign of this coefficient decides attraction on the physical half-line. At $\zeta=0$ and $u_d=0$, the dimensionful de Sitter scale is arbitrary. A double-zero eigenvalue or $T=0$, $L>0$ requires nonlinear analysis before assigning asymptotic stability.
The algebraic limit $B=0$ has $X=A$, $m=1+u-A$. Substitution in the matter balance gives $2(1+2u-A)s=3(u_d-u)$. Away from zeros of the coefficient, this is a one-dimensional model with $u'=3u(u_d-u)/(1+2u-A)$; the eigenvalues at its simple equilibria $0,u_d$ are respectively $3u_d/(1-A)$ and $-3u_d/(1+2u_d-A)$. A vanishing denominator must be tested in the undivided relation.
\subsection{Exact Einstein limit and flat \texorpdfstring{$\Lambda$CDM}{LambdaCDM}}
The deformation can be isolated by taking $\zeta=0$ while holding $A$, $B$, $b$, $H_0$ and $\rho_{m0}$ fixed. Let $Y=(H/H_0)^2$ in this limit. The Friedmann constraint gives $mY=(1-A)Y-BY'/2$ and $XY=AY+BY'/2$. The matter balance then yields
\begin{equation}
\begin{gathered}
Y''+
\left[
3(1+b)-\frac{2(1-A)}{B}
\right]Y'
+\frac{6u_d}{B}Y=0,
\\[2mm]
Y(0)=1,
\qquad
Y'(0)=2\frac{1-m_0-A}{B}.
\end{gathered}
\label{eq:gup-einstein-limit}
\end{equation}
The characteristic polynomial has discriminant $D$. Its roots for $D>0$ are $2s_+$ and $2s_-$, and the solution is a linear combination of the two exponential modes. At $D=0$ it takes the form $(C_1+C_2N)\exp(2s_*N)$. A two-mode expansion is also obtained for density-linear transfers in the strict Ricci model~\cite{Fu2012Ricci}. Equation~\eqref{eq:gup-einstein-limit} gives its counterpart for the two independent density coefficients used here.
There is an exact background check on the normalization. On $u=0$, choosing $A=1$, $B=2/3$ and $b=0$ gives $s=-3m/2$ and $m'=-3m(1-m)$. Integration yields $H^2/H_0^2=m_0 a_0^3/a^3+1-m_0$, the expansion law of flat dust plus a cosmological constant, the dust--vacuum part of the flat $\Lambda$CDM background used for late-time comparisons~\cite{Planck2020Parameters}. This limit fixes both the sign of the interaction-free matter dilution and the coefficient of the derivative term.

\subsection{Phase portrait and expansion history}
To exhibit the effect of a transverse GUP mode, take $A=0.8$, $B=0.5$ and $b=0.03$. In the notation of the thermodynamic section these values correspond to $\alpha=0.8/(8\pi)$ and $\beta=0.5/(8\pi)$. We integrate the background equations without the expansion in $\beta$ used for the fundamental relation. Table~\ref{tab:gup-example} gives the stability and physical character of the three points for the negative-deformation branch.
\begin{table*}[t]
\centering
\caption{Equilibria for the illustrated branch. Here
$f_m=\rho_m/(\rho_m+\rho_x)$ and
$w_g=w_{\rm eff}^{\rm geom}$.
Eigenvalues refer to forward evolution in $N$.}
\label{tab:gup-example}

\renewcommand{\arraystretch}{1.3}
\setlength{\tabcolsep}{12pt}

\begin{tabular}{lcccccl}
\hline
Point & $f_m$ & $q$ & $w_g$ & $\lambda_1$ & $\lambda_2$ & Character \\
\hline
$P_+$ & $0.94879$ & $0.49757$ & $-0.00162$
& $3.70028$ & $-2.99514$ & Matter-like saddle \\

$P_-$ & $0.02371$ & $-1.35257$ & $-1.23505$
& $-3.70028$ & $0.70514$ & Superaccelerating saddle \\

$P_{\rm dS}$ & $0.02913$ & $-1$ & $-1$
& $-2.99215$ & $-0.70585$ & Stable de Sitter node \\
\hline
\end{tabular}
\end{table*}
\begin{figure*}[t]
    \centering
    \includegraphics[width=0.75\textwidth]{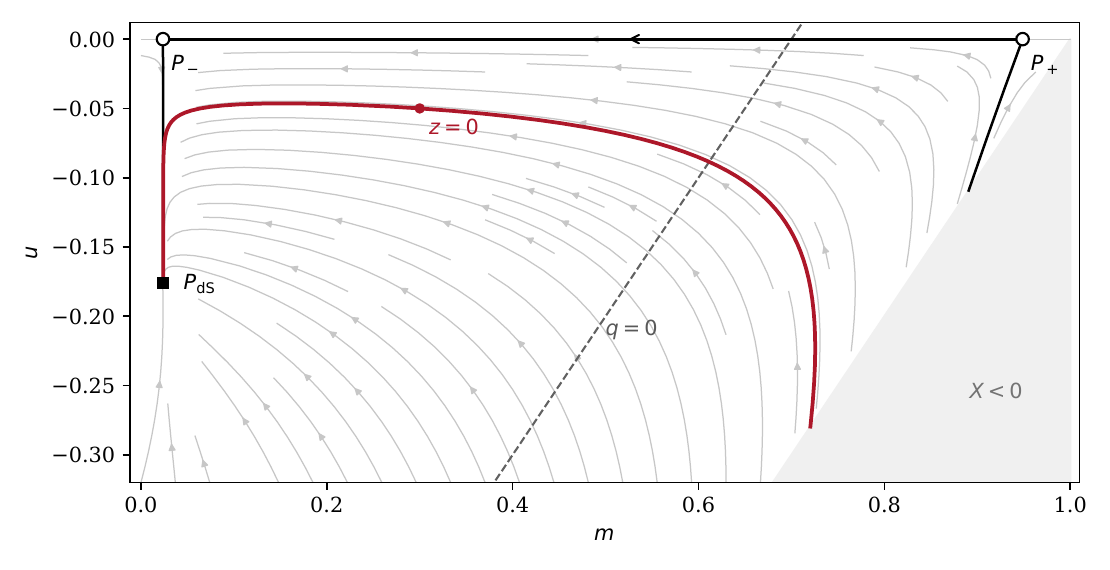}
    \caption{Phase portrait for the parameters of Table~\ref{tab:gup-example}. Open circles denote saddles, the square the de Sitter sink, and the red curve the physical trajectory. Arrows indicate increasing $N$.}
    \label{fig:gup-phase}
\end{figure*}
The open circles in Fig.~\ref{fig:gup-phase} correspond to the first two rows of Table~\ref{tab:gup-example}. At $P_+$ the matter fraction is $0.949$ and $q=0.498$, close to the dust value $1/2$. A transverse perturbation decays as $\delta u\propto e^{-2.995N}$ locally. Along the boundary the positive eigenvalue instead drives the solution away from $P_+$. Since $F(m)<0$ between the roots, the horizontal arrow gives an exact connection from $P_+$ to $P_-$. At the latter point $q<-1$, and the signs of the two modes are reversed. The Einstein flow approaches $P_-$ along the boundary, whereas an arbitrarily small displacement into $u<0$ grows locally as $|\delta u|\propto e^{0.705N}$. The black branches in Fig.~\ref{fig:gup-phase} trace these transverse directions beyond the linear neighborhoods of the saddles.
The red orbit crosses the dashed acceleration threshold $m=1+u-A+B$ and passes through $(0.30,-0.05)$ today. At that state $s=-0.30$, so $u'>0$ and the trajectory initially moves toward the Einstein boundary. Its subsequent turn occurs at $s=0$. On this line $s'=3(u-u_d)/B$, which is positive at the crossing, so $H$ attains a local minimum and $u$ reaches its least negative value. After the turn $s>0$ and $u$ decreases toward the interior node. 

\begin{figure*}[t]
\centering\includegraphics[width=\textwidth]{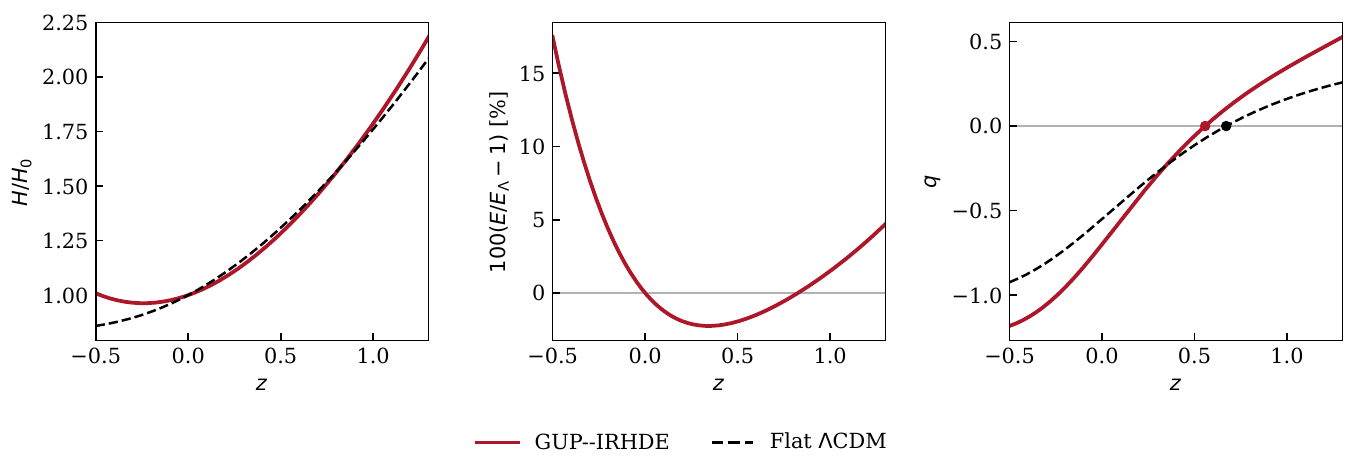}
\caption{Expansion history, relative Hubble-rate difference and deceleration for equal $H_0$ and $m_0$. Red solid curves give GUP--IRHDE; black dashed curves give flat $\Lambda$CDM. The markers locate the transitions to acceleration. Negative redshift denotes future evolution.}
\label{fig:gup-expansion}
\end{figure*}

The square in Fig.~\ref{fig:gup-phase} therefore marks a de Sitter limit approached from the superaccelerating side. Both eigenvalues in the last row of Table~\ref{tab:gup-example} are real and negative, consistent with approach without spiraling. Although $H$ tends to a constant, the source $3Hb\rho_x$ remains finite and maintains $\rho_m/\rho_x=b$.
Set $m_0=0.30$ and $u_0=-0.05$, giving $X_0=0.65$. We match $H_0$ and the present physical matter density to a flat $\Lambda$CDM reference with $\Omega_{m0}^{\Lambda}=m_0$. Here $m_0$ is defined with respect to $3H_0^2/(8\pi)$. The present material fraction on the GUP orbit is $m_0/(1+u_0)\simeq0.316$. The selected $u_0$ fixes $\zeta H_0^2=-0.025$. If one writes $\zeta=\zeta_0\ell_p^2$, this magnitude corresponds to $|\zeta_0|\sim10^{120}$ for $H_0$ of order $70\,{\rm km\,s^{-1}\,Mpc^{-1}}$ (with $\ell_p$ expressed as a Planck time for this estimate). The orbit is therefore a phenomenological illustration of a finite deformation at late times. Its normalization does not follow from a Planck-scale coefficient of order unity. With $E=H/H_0$ and $z=e^{-N}-1$,
\begin{equation}
\begin{aligned}
E_{\rm GUP}^2
&=\frac{u}{u_0},\qquad
E_\Lambda^2
=m_0(1+z)^3+1-m_0,\\[2mm]
q_{\rm GUP}
&=-1-\frac{1+u-m-A}{B},\\[2mm]
q_\Lambda
&=-1+\frac{3m_0(1+z)^3}{2E_\Lambda^2}.
\end{aligned}
\end{equation}
The left panel of Fig.~\ref{fig:gup-expansion} shows the common normalization $E(0)=1$. The slopes already distinguish the two models there. From $dE/dz=E(1+q)/(1+z)$, one obtains $dE/dz|_0=0.30$ for the GUP orbit and $0.45$ for the reference model. Thus the red curve initially lies below the dashed curve toward positive redshift. Toward negative redshift the GUP curve reaches its minimum at $z\simeq-0.242$, the same turning point identified in Fig.~\ref{fig:gup-phase}. In flat $\Lambda$CDM, $dE_\Lambda/dz$ remains positive throughout the displayed interval.

The middle panel resolves the part of the expansion history where the two curves are closest. Defining $\Delta_E=100(E_{\rm GUP}/E_\Lambda-1)$, we find a minimum of approximately $-2.25\%$ at $z=0.343$. The residual returns to zero at $z=0.826$ and reaches about $+1.5\%$ at $z=1$. Its sign reversal follows from the cumulative difference in deceleration,
\begin{equation}
 \ln\frac{E_{\rm GUP}(z)}{E_\Lambda(z)}
 =\int_0^z\frac{q_{\rm GUP}(v)-q_\Lambda(v)}{1+v}\,dv .
\end{equation}
Thus an extremum of the fractional difference occurs when the two deceleration parameters agree, whereas a second crossing of the expansion rates requires the integrated difference to vanish. In particular, the sign change in the residual is distinct from the transition to acceleration in either model.

The right panel of Fig.~\ref{fig:gup-expansion} locates these transitions at the two intersections with $q=0$. The GUP orbit crosses at $z_{\rm tr}=0.557$, below the flat $\Lambda$CDM value $z_{\rm tr}=[2(1-m_0)/m_0]^{1/3}-1=0.671$. Nevertheless, the GUP orbit has the more negative deceleration parameter today, $-0.70$ compared with $-0.55$. Its future crossing of $q=-1$ is the condition $\dot H=0$, explaining the minimum in the left panel. The residuals in the middle panel include the effects of the Ricci density, the transfer and the deformation. Using Eq.~\eqref{eq:gup-einstein-limit} with the same $A$, $B$, $b$ and $m_0$ gives $q_0=-0.80$, $z_{\rm tr}\simeq0.650$ and $E(1)\simeq1.677$. The corresponding GUP values are $-0.70$, $0.557$ and $1.787$. These paired predictions quantify the effect of switching on the deformation under the stated matching conditions.
Past integration reaches $X=0$ at $z\simeq1.420$ and $u\simeq-0.280$, before the branch extremum $u=-1/2$. At this intersection $X'\simeq0.751>0$, so continuing backward would enter $X<0$. This boundary is reached before the orbit can realize an extended matter-dominated epoch with positive dark-sector densities. There is also a stronger restriction from the quartic Friedmann constraint itself. For $u_0=-0.05$, its maximum density and the Hubble rate at that maximum are
\begin{equation}
\begin{aligned}
\frac{\rho_{\max}}{\rho_{c0}}
&=-\frac{1}{4u_0}=5,
\qquad
\rho_{c0}=\frac{3H_0^2}{8\pi},\\[2mm]
\frac{H_{\max}}{H_0}
&=\sqrt{-\frac{1}{2u_0}}=\sqrt{10}.
\end{aligned}
\end{equation}This constant deformation cannot reproduce the high densities of the standard radiation-dominated era, so the benchmark illustrates only the model's late-time attractors. The GUP trajectory approaches $H_d/H_0=\sqrt{0.176/0.05}\simeq1.876$. The flat $\Lambda$CDM reference also tends to $q=-1$, with $H_\infty/H_0=\sqrt{0.70}\simeq0.837$ and a vanishing matter fraction. By contrast, the exact Einstein-limit IRHDE trajectory at fixed $A$, $B$ and $b$ has a nonzero coefficient of the $e^{2s_-N}$ mode. Since $s_->0$, $H$ grows asymptotically as $e^{s_-N}$ and the remaining proper-time integral $\int^\infty dN/H$ converges. This is the Big Rip behavior associated with sustained superacceleration~\cite{Caldwell2003Doomsday}. The GUP benchmark instead superaccelerates after the crossing, with $q\to-1$ as $N\to\infty$ and an infinite remaining proper time. The different endpoints illustrate how the transverse instability of $P_-$ and the interior de Sitter sink change the future of this branch.

\subsection{Forward convergence of the benchmark orbit}
The local eigenvalues determine the behavior near $P_{\rm dS}$.
To establish whether the benchmark at $(m_0,u_0)$ reaches this point,
we use a monotone function on the negative-deformation branch.
For $u\ne0$, substituting $s=u'/(2u)$ and
$m=1+u-A-Bs$ into Eq.~\eqref{eq:gupflow} gives
\begin{equation}
\begin{aligned}
u''&+\gamma(u)u'
+\frac{6}{B}u(u_d-u)=0,
\\[2mm]
\gamma(u)
&=3(1+b)-\frac{2(1-A+2u)}{B}.
\end{aligned}
\label{eq:gup-second-order}
\end{equation}
For $B>0$ and $3(1+b)\ge2(1-A)/B$, the coefficient
$\gamma(u)$ is positive throughout $u<0$. Define
\begin{equation}
 \mathcal E=\frac{(u')^2}{2}+\mathcal V(u),
 \qquad
 \mathcal V(u)=\frac{3u_d}{B}u^2-\frac{2}{B}u^3.
 \label{eq:gup-lyapunov}
\end{equation}
Equation~\eqref{eq:gup-second-order} gives
$\mathcal E'=-\gamma(u)(u')^2$. This identity excludes
nonconstant periodic orbits contained in the region with
$\gamma>0$. Linearization at $u_d$ also gives
$\gamma(u_d)=-T$ and $\mathcal V''(u_d)=L$, in agreement
with the two-dimensional Jacobian.
For the benchmark, $u'_0=0.030$ and
$\mathcal E_0=-0.00169$, whereas
$\mathcal V(0)=0$ and $\mathcal V(-1/2)=0.236$.
Since $\mathcal E\ge\mathcal V$ and $\mathcal E$ is nonincreasing, the orbit remains bounded away from both
ends of the Einstein-connected branch in forward evolution.
The density conditions can also be checked. On $X=0$,
one has $u'=-2Au/B$ and thus
\begin{equation}
\begin{aligned}
\left.\mathcal E\right|_{X=0}
&=\left(\frac{2A^2}{B^2}+\frac{3u_d}{B}\right)u^2
-\frac{2}{B}u^3
\\[2mm]
&=4.064\,u^2-4u^3>0,
\qquad (u<0).
\end{aligned}
\end{equation}
This boundary is inaccessible from $\mathcal E_0<0$.
At $m=0$ and $X>0$, the flow points inward because
$m'=3bX>0$. The forward orbit therefore stays in the
physical region. On its compact forward closure,
$\mathcal E$ approaches a limit, and any invariant
accumulation set must lie in $u'=0$. Within the branch,
Eq.~\eqref{eq:gup-second-order} allows an invariant
solution with $u'=0$ only at $u=u_d$. Recovering
$m=bA$ then proves convergence to $P_{\rm dS}$ for the
stated initial conditions.

\subsection{Scope of the background comparison}
The expansion residuals describe the benchmark under common present-day normalizations. Cosmic chronometers probe $H(z)$ through differential galaxy ages~\cite{Jimenez2002Ages}, with correlated stellar-population systematics entering the covariance~\cite{Moresco2020Chronometers}. Type Ia supernovae, such as Pantheon+, constrain luminosity distances and require a calibration to fix the absolute scale~\cite{Brout2022Pantheon}. The DESI DR2 BAO measurements constrain distances relative to the sound horizon $r_d$~\cite{DESI2025DR2}. A prediction of $r_d$ would require an early-time extension with a specified baryon and radiation sector. Any joint likelihood for this model would also have to verify density positivity and branch membership over the redshift range used. The illustrative orbit cannot be inserted as it stands into a likelihood extending beyond its $X=0$ event.

The critical-point eigenvalues govern perturbations of the homogeneous flow. They give no dispersion relation for inhomogeneous modes. At the perturbation level, an energy transfer specified only as $Q$ at the background still requires a covariant prescription for energy and momentum transfer, a pressure-perturbation closure and a specification of how the modified gravitational sector enters the perturbation equations. The large-scale instabilities found in some interacting fluid models~\cite{Valiviita2008Instability} illustrate the need for this independent test. Moreover, a background expansion history alone generally leaves degeneracies in the dark-sector split~\cite{Kunz2009Degeneracy}. The benchmark establishes a change in the homogeneous attractor structure and supplies theoretical expansion histories for comparison with flat $\Lambda$CDM.

\subsection{Admissible regions and the sign of the GUP deformation} \label{sec:gup-sign}

For an expanding solution with positive total material density, the normalized fractions are
\begin{equation}
 f_m=\frac{m}{1+u},\qquad f_x=\frac{X}{1+u}.
\end{equation}
Matter dominates the material budget for $m>(1+u)/2$, and holographic dark energy dominates for $m<(1+u)/2$. A matter-like expansion additionally requires $q\simeq1/2$. For $B>0$, acceleration requires $X>A-B$, while superacceleration requires $X>A$. Both inequalities reverse if $B<0$.

Nonnegative material densities require $0\le m\le1+u$, with $1+u>0$ when the fractions are used. For $\zeta<0$, the Einstein-connected branch is restricted to $-1/2<u<0$. The interval $-1<u<-1/2$ can also contain nonnegative densities, but it belongs to the second algebraic root, on which $d(\rho_m+\rho_x)/d(H^2)<0$. The two roots meet at $u=-1/2$, where the material density reaches its maximum. For $u<-1$ the total material density is negative.

Admissibility at a given time must be supplemented by a trajectory test. On $m=0$, one has $m'=3bX$, so $b\ge0$ prevents forward exit through that boundary. On $X=0$, the forward inward condition is
\begin{equation}
 X'=3(1+u)-\frac{2A}{B}(1+2u)\ge0.
 \label{eq:gup-inward-x}
\end{equation}
For $A\ge0$ and $B>0$, this condition holds throughout $-1/2<u<0$ if $A/B\le3/2$, and throughout $u>0$ if $A/B\le3/4$. At the branch junction $u=-1/2$, a vector pointing into the Einstein-connected branch requires $X\le A$ for $B>0$. The sufficient condition along the entire physical junction is $A\ge1/2$. For a comparison at positive redshift, the density and branch tests must also be applied during backward integration.

Define $C=(1+b)A$, so that $u_d=C-1$ at the finite-$H$ de Sitter point. With $A>0$ and $b\ge0$, existence on the Einstein-connected negative branch requires $1/2<C<1$, whereas existence on the positive branch requires $C>1$. A hyperbolic de Sitter attractor requires $L=-6u_d/B>0$ and $T<0$, with $T$ and $L$ defined after Table~\ref{tab:gup-points}. Hence the signs of $B$ and
$\zeta$ must be opposite at such an attractor. For $B>0$, the trace condition on the negative branch is
\begin{equation}
 2[bA+(1+b)A-1]<3B(1+b).
 \label{eq:gup-sink-sign}
\end{equation}
For $B<0$ and $C>1$, the trace is negative under the same material assumptions and the positive branch admits a sink. For $B>0$, the de Sitter point on the positive branch is a saddle whenever it exists. Transient acceleration remains
possible on that branch.

\begin{table*}[t]
\centering
\caption{Physical regions and homogeneous stability for $B\ne0$. The finite-$H$ de Sitter rows assume $A>0$ and $b\ge0$. Here $C=(1+b)A$.}
\label{tab:gup-admissible}
\small
\begin{tabular}{@{}l@{\hspace{10pt}}l@{\hspace{10pt}}l@{\hspace{10pt}}l@{}}
\hline
Sector & Existence or domain & Stability or status & Material fractions \\
\hline \\[0.5pt]
$P_\pm$ on $u=0$ &
\parbox[t]{0.22\textwidth}{\raggedright
$D>0$ and $0\le m_\pm\le1$.\strut} &
\parbox[t]{0.28\textwidth}{\raggedright
$P_-$: sink/saddle; $P_+$: saddle/source, according to $s_\pm$.
For the Einstein subsystem, use $\pm\sqrt{D}$.\strut} &
\parbox[t]{0.23\textwidth}{\raggedright
$f_m=m_\pm$; matter dominates for $m_\pm>1/2$.
Exact dust requires $A=3B/2$.\strut}\\[30pt]
$P_{\rm dS}$, $\zeta<0$ &
\parbox[t]{0.22\textwidth}{\raggedright
$1/2<C<1$ on the Einstein-connected branch.\strut} &
\parbox[t]{0.28\textwidth}{\raggedright
For $B>0$, a sink for $T<0$ and a source for $T>0$.
For $B<0$, a saddle.\strut} &
\parbox[t]{0.23\textwidth}{\raggedright
$f_m=b/(1+b)$; matter (dark energy) dominates for $b>1$ ($b<1$).\strut}\\[30pt]
$P_{\rm dS}$, $\zeta>0$ &
\parbox[t]{0.22\textwidth}{\raggedright $C>1$.\strut} &
\parbox[t]{0.28\textwidth}{\raggedright
Saddle for $B>0$. Sink for $B<0$.\strut} &
\parbox[t]{0.23\textwidth}{\raggedright
Same stationary fractions as above.\strut}\\[20pt]
Second root, $\zeta<0$ &
\parbox[t]{0.22\textwidth}{\raggedright
$-1<u<-1/2$, $0\le m\le1+u$.\strut} &
\parbox[t]{0.28\textwidth}{\raggedright
Non-Einstein branch; de Sitter requires $0<C<1/2$.\strut} &
\parbox[t]{0.23\textwidth}{\raggedright
Both densities can be nonnegative.\strut}\\[20pt]
Density exclusions &
\parbox[t]{0.22\textwidth}{\raggedright
$u<-1$, $m<0$, or $m>1+u$.\strut} &
\parbox[t]{0.28\textwidth}{\raggedright
At least one density is negative; $u=-1$ requires $m=X=0$.\strut} &
\parbox[t]{0.23\textwidth}{\raggedright
Fractions are undefined when $m+X=0$.\strut}\\
\hline
\end{tabular}
\end{table*}

Table~\ref{tab:gup-admissible} gives the classification away from the nonhyperbolic cases discussed after Table~\ref{tab:gup-points}. The case $C=1$ meets the Einstein boundary, and $C=1/2$ lies at the negative-branch junction. In the strict Ricci case, $A=2B>0$, the negative-branch existence interval becomes $1/[4(1+b)]<B<1/[2(1+b)]$. On this interval, $T=b-3+2u_d/B<0$ for $0\le b\le1$. The benchmark uses independent $A$ and $B$.

The sign selection therefore concerns the existence of an attracting finite-$H$ de Sitter state within the chosen dark-sector model. Other GUP implementations constrain different deformation parameters under different assumptions. For example, Ref.~\cite{paliathanasis2025challenging} finds a preference for a negative deformation in a different higher-order cosmological model fitted to expansion data.


\subsection{Present-day domain and comparison with flat \texorpdfstring{$\Lambda$CDM}{LambdaCDM}} \label{sec:gup-comparison}

For $m_0>0$, present-day density positivity requires $u_0\ge m_0-1$, with a strict inequality if $X_0>0$. The negative Einstein-connected branch additionally requires $u_0>-1/2$. For $(A,B,b,m_0)=(0.8,0.5,0.03,0.30)$, the present-day domain is therefore $-1/2<u_0<0$ for negative deformation and $u_0>0$ for positive deformation. At fixed $H_0$, these intervals correspond to $\zeta=u_0/(2H_0^2)$. In this family,
\begin{equation}
 X_0=0.70+u_0,\qquad q_0=-0.80-2u_0.
\end{equation}
Matter has the larger material fraction for $u_0<-0.40$. Present acceleration occurs for $u_0>-0.40$, and present superacceleration requires $u_0>0.10$.

At the same $H_0$ and $\rho_{m0}$, the general difference in present deceleration relative to flat $\Lambda$CDM is
\begin{equation}
 q_0-q_{\Lambda0}
 =-\frac{1+u_0-m_0-A}{B}-\frac{3m_0}{2}.
 \label{eq:gup-q0-residual}
\end{equation}
For the parameter values above, the difference is $-0.25-2u_0$. Since $dE/dz|_0=1+q_0$, the GUP--IRHDE curve starts above the flat $\Lambda$CDM curve at small positive redshift for $u_0<-0.125$, and below it for $u_0>-0.125$. At $u_0=-0.125$ the slopes agree.This comparison is local in redshift. The residual can change sign at finite $z$, as in Fig.~\ref{fig:gup-expansion}.

\begin{table}[t]
\centering
\caption{Illustrative histories for fixed $(A,B,b,m_0)=(0.8,0.5,0.03,0.30)$ and common $H_0$. Flat $\Lambda$CDM gives $q_0=-0.55$, $E(0.5)=1.309$, and $E(1)=1.761$. A dash denotes a redshift beyond the first physical boundary.} \label{tab:gup-scan}
\small
\setlength{\tabcolsep}{6pt}
\renewcommand{\arraystretch}{1.8}
\begin{tabular}{@{}rrrrl@{}}
\hline
$u_0$ & $q_0$ & $E(0.5)$ & $E(1)$ & First past boundary \\
\hline 
$-0.200$ & $-0.40$ & $1.471$ & --      & $u=-1/2$ at $z=0.577$ \\
$-0.125$ & $-0.55$ & $1.365$ & --      & $X=0$ at $z=0.900$ \\
$-0.050$ & $-0.70$ & $1.283$ & $1.787$ & $X=0$ at $z=1.420$ \\
$0$      & $-0.80$ & $1.238$ & $1.677$ & None through $z=2$ \\
$0.050$  & $-0.90$ & $1.199$ & $1.592$ & None through $z=2$ \\
$0.150$  & $-1.10$ & $1.133$ & $1.470$ & None through $z=2$ \\
\hline
\end{tabular}
\end{table}
Table~\ref{tab:gup-scan} was obtained by integrating Eq.~\eqref{eq:gupflow} backward from the present while monitoring $m=0$, $X=0$, and the negative-branch junction up to $z=2$. In particular, $u_0=-0.125$ reproduces the flat $\Lambda$CDM slope at $z=0$ but reaches $X=0$ before $z=1$. Independently of the holographic dynamics, the negative branch has $\rho_{\max}/\rho_{c0}=1/(4|u_0|)$. If an extension must reach a specified material density $\rho_{\rm req}(z_\star)$, it must satisfy
\begin{equation}
 |u_0|\le
 \frac{\rho_{c0}}{4\rho_{\rm req}(z_\star)}.
\end{equation}
This is a necessary density condition, with equality at the branch junction. The separate bounds on $\rho_m$ and $\rho_x$ must still be verified along the orbit.


\subsection{A dust--vacuum control and the Hubble tension}
\label{sec:gup-hubble}

The left panel of Fig.~\ref{fig:gup-expansion} compares histories with the same $H_0$. In a flat background, the dimensionless luminosity distance satisfies
\begin{equation}
 \frac{H_0D_L(z)}{1+z}=\int_0^z\frac{dv}{E(v)}
\end{equation}
in units $c=1$. At a fixed redshift, a lower $E(v)$ throughout the integral increases the dimensionless distance and can allow a higher $H_0$ in a fit to the same absolute distance. The benchmark residual in $E(z)$ changes sign, so its effect on an integrated distance depends on the redshift interval. The common normalization in the figure fixes $H_0$ by construction.

To isolate the gravitational correction, consider conserved dust and a separately conserved vacuum component in the same quartic Friedmann equation. Set $Y=E^2$, with $Y(0)=1$ and $\rho_\Lambda/\rho_{c0}=1+u_0-m_0\ge0$. The normalized equation is
\begin{equation}
 Y+u_0Y^2=1+u_0+m_0[(1+z)^3-1].
 \label{eq:gup-dust-vacuum}
\end{equation}
On the Einstein-connected root, $1+2u_0Y>0$. For $m_0>0$ and $z>0$ in the domain of this root, $Y>1$. The flat $\Lambda$CDM reference with the same $H_0$
and $\rho_{m0}$ has $Y_\Lambda=1+m_0[(1+z)^3-1]$. It follows that
\begin{equation}
 Y-Y_\Lambda=u_0(1-Y^2).
\end{equation}
Thus the quartic term lowers $E(z)$ for $u_0>0$ and raises it for $u_0<0$ in this dust--vacuum control. In particular, $dE/dz|_0=3m_0/[2(1+2u_0)]$.
The lower small-redshift expansion rate of the negative-deformation IRHDE benchmark relative to flat $\Lambda$CDM depends on the dark-sector dynamics.

Assessing whether the deformation alleviates the Hubble tension requires separate inferences of $H_0$, using a calibrated local distance ladder~\cite{Riess2022SH0ES} and either an early-time determination or an inverse distance ladder. The sound horizon must be predicted by a specified early-time extension or supplied with an explicit calibration. The comparison should quantify the remaining disagreement and the change in fit quality relative to flat $\Lambda$CDM~\cite{Schoneberg2022Olympics}. The background results provide a basis for such a test over redshift intervals in which both material densities remain nonnegative.

\section{Conclusions}
\label{concl sec}
In this work, we have investigated the thermodynamics of the apparent horizon in a spatially flat FLRW universe within a higher-order GUP framework, incorporating an interacting Ricci-type holographic dark-energy model. The GUP corrections modify the Friedmann equations through terms quadratic in the Hubble parameter, while the IRHDE density introduces an additional dependence on the geometric evolution through $\dot H$. This framework provides a setting to explore how quantum-gravitational corrections and dark-sector interactions affect the thermodynamic properties of cosmological horizons. Identifying the dark-matter energy enclosed by the apparent horizon as the internal energy, $U=\rho_m V$, we constructed a perturbative fundamental relation to first order in $\beta$. The threshold $\alpha_c=1/(8\pi)$ separates two thermodynamic regimes through the sign of $\mathcal{A}_{\alpha}=1/2-4\pi\alpha$. Although not a thermodynamic critical point, it governs the branch structure and, at leading order, the existence of spinodal points, positive-temperature regions, and nonzero lower bounds for entropy and internal energy. In pure Einstein gravity \cite{cai2005first}, i.e., $\zeta=\alpha=\beta=0$, both minima vanish, $S_{\min}=U_{\min}=0$, and entropy increases monotonically with internal energy. By contrast, in the GUP--IRHDE framework, $\mathcal{A}_{\alpha}\zeta>0$ yields a nonzero minimum energy at $R_*=\sqrt{\zeta/\mathcal{A}_{\alpha}}$, with $U_{\min}=2\sqrt{\mathcal{A}_{\alpha}\zeta}+\beta U_1(R_*)$ to first order, and consequently a nonzero lower entropy bound. This suggests that GUP and holographic corrections restrict access to arbitrarily low-entropy states, motivating further investigation from a statistical-mechanical perspective.

We also analyzed the geometric Kodama--Hayward and thermodynamic temperatures, which provide complementary descriptions of the apparent horizon and generally do not coincide. We restrict the analysis to $w_x=-1$, as required for consistency between the unified and thermodynamic first laws, following the discussion in Ref.~\cite{romero2026quasi}. The thermodynamic temperature becomes negative in the $\alpha>\alpha_c$ regime for the parameter ranges considered. For $\alpha<\alpha_c$, its profiles can develop a local maximum for positive $\zeta$, indicating a spinodal instability. Moreover, for $\zeta<0$ and $\alpha<\alpha_c$, the geometric temperature exhibits nonmonotonic behavior in certain parameter regions. This departure from the Schwarzschild-like profile is exclusive to the holographic fluid and originates from the $\dot{H}$ contribution, highlighting its influence on the horizon's thermal response. Although the holographic fluid does not modify the Hayward unified first law, Eq.~\eqref{FirstLaw}, since it enters only through the dynamical system, the thermodynamic formulation based on the fundamental relation, Eq.~\eqref{fundamental_pert}, explicitly incorporates its parameters. Nevertheless, the spinodal points remain unchanged at linear order in $\beta$, while possible higher-order modifications remain to be investigated. Future work could explore the geometric structure of apparent-horizon thermodynamics within geometrothermodynamics \cite{quevedo2026geometrothermodynamics,romero2026geometric} and consider alternative equations of state, such as the interacting Chaplygin--Jacobi gas \cite{aguilar2026interacting}.

The autonomous system identifies the density and branch conditions under which a cosmological orbit is physical. Nonnegative material densities require $0\le m\le1+u$, and matter dominates the material budget when $m>(1+u)/2$. For $\zeta<0$, the Einstein-connected branch occupies $-1/2<u<0$. Its junction at $u=-1/2$ sets the maximum material density. The flow can also reach $\rho_x=0$ before reaching that junction. Thus positivity and branch membership must be checked along the entire trajectory over the redshift interval of interest. The equilibrium and density conditions are summarized in Table~\ref{tab:gup-admissible}.

The sign of the deformation has a definite dynamical implication under specified assumptions. For $A>0$, $b\ge0$, and $B>0$, a hyperbolic finite-$H$ de Sitter attractor on the Einstein-connected branch requires $\zeta<0$, $1/2<(1+b)A<1$, and a negative Jacobian trace. For $B>0$ and $\zeta>0$, the finite-$H$ de Sitter point is a saddle whenever it exists, although transient acceleration remains possible. If $B<0$ and $(1+b)A>1$, the positive deformation instead admits a de Sitter attractor. At the interacting de Sitter equilibrium, $\rho_m/\rho_x=b$ and $w_x=-(1+b)$. The thermal profiles were evaluated with $w_x=-1$, so their direct application to this dynamical endpoint requires accounting for the different equation of state. The sign criterion derived here pertains to the homogeneous dynamics and the chosen holographic cutoff. Observational sign preferences reported for other higher-order GUP models refer to their own deformation parameters and likelihoods~\cite{paliathanasis2025challenging}.

For the benchmark $(A,B,b,m_0,u_0)=(0.8,0.5,0.03,0.30,-0.05)$, the phase portrait contains a matter-like saddle, a superaccelerating saddle, and a stable de Sitter node (Table~\ref{tab:gup-example}). A monotonic function establishes that the selected orbit remains physical in forward time and converges to the node. In the Einstein-limit IRHDE solution with the same $A$, $B$, $b$, $H_0$, and $\rho_{m0}$, the future proper-time integral converges and the evolution ends in a Big Rip~\cite{Caldwell2003Doomsday}. In the GUP benchmark, the physical past trajectory terminates at $\rho_x=0$ at $z\simeq1.420$, before reaching the negative-branch junction. This cutoff, together with the density ceiling and the magnitude of the illustrative deformation, limits the benchmark to late-time dynamics.

At the same $H_0$ and $\rho_{m0}$, the benchmark enters accelerated expansion at $z_{\rm tr}\simeq0.557$, compared with $z_{\rm tr}\simeq0.671$ for flat $\Lambda$CDM and $z_{\rm tr}\simeq0.650$ for the Einstein-limit IRHDE solution. The residual in the normalized expansion rate $E(z)=H(z)/H_0$ changes sign at finite redshift in Fig.~\ref{fig:gup-expansion}. Table~\ref{tab:gup-scan} also shows that matching the present $\Lambda$CDM slope is compatible with an early exit from the physical domain. For instance, $u_0=-0.125$ gives the same slope at $z=0$ and reaches $\rho_x=0$ at $z\simeq0.900$. The separate dust--vacuum calculation shows that, at fixed $H_0$ and $\rho_{m0}$, the quartic correction lowers $E(z)$ for $\zeta>0$ and raises it for $\zeta<0$ at positive redshift on the Einstein-connected branch. The change in the expansion history therefore depends on the material sector as well as on the sign of the deformation.

The modification of $E(z)$ can shift a distance-based inference of $H_0$. Assessing whether it alleviates the Hubble tension requires independent, consistently calibrated inferences of $H_0$, including a local distance-ladder determination~\cite{Riess2022SH0ES} and an early-time or inverse-distance-ladder determination with an explicit treatment of the sound horizon~\cite{Schoneberg2022Olympics}. The present comparisons fix $H_0$ by construction and establish the background predictions and physical domains needed for such a test. Extending the stability assessment to inhomogeneous modes requires a covariant prescription for the dark-sector transfer and a perturbation theory for the modified gravitational sector~\cite{Valiviita2008Instability}.

\section*{Acknowledgments}
CRF acknowledges support from Conahcyt-Mexico, grant No. 4003366. C.R.-B. acknowledges the 2025 Scientific Research Project (PIC 2025) ``Energ\'ia oscura hologr\'afica'' (project code 39762510110), within whose framework this work was conducted. The project was approved by the Vice-Rectorate for Research of the Universidad Nacional de Trujillo, Peru, under Resolution No.~139-2026-VIN/UNT.

\setlength{\jot}{10pt}  

 \setlength{\bibsep}{0pt}
 \bibliographystyle{unsrt}
\bibliography{ref.bib}

@article{misner1964relativistic,
  title={Relativistic equations for adiabatic, spherically symmetric gravitational collapse},
  author={Misner, Charles W and Sharp, David H},
  journal={Physical Review},
  volume={136},
  number={2B},
  pages={B571},
  year={1964},
  publisher={APS}
}

@article{romero2026quasi,
  title={Quasi-homogeneous thermodynamics and microscopic structure of a quantum-corrected FLRW universe},
  author={Romero-Figueroa, Carlos E. and Quevedo, Hernando},
  journal={Nuclear Physics B},
  volume={1029},
  pages={117529},
  year={2026},
  publisher={Elsevier}
}

@article{feng2024phase,
  title={Phase transitions, critical behavior and microstructure of the FRW universe in the framework of higher order GUP},
  author={Feng, Zhong-Wen and Li, Shi-Yu and Zhou, Xia and Abdusattar, Haximjan},
  journal={Physics of the Dark Universe},
  volume={46},
  pages={101719},
  year={2024},
  publisher={Elsevier}
}

@article{sanchez2023thermodynamics,
  title={Thermodynamics of the FLRW apparent horizon},
  author={S{\'a}nchez, Luis M and Quevedo, Hernando},
  journal={Physics Letters B},
  volume={839},
  pages={137778},
  year={2023},
  publisher={Elsevier}
}

@article{du2022new,
  title={New generalized uncertainty principle with parameter adaptability for the minimum length},
  author={Du, Xin-Dong and Long, Chao-Yun},
  journal={Journal of High Energy Physics},
  volume={2022},
  number={63},
  pages={1--16},
  year={2022},
  publisher={Springer},
  doi={10.1007/JHEP10(2022)063}
}

@article{maggiore1993algebraic,
  title={The algebraic structure of the generalized uncertainty principle},
  author={Maggiore, Michele},
  journal={Physics Letters B},
  volume={319},
  number={1-3},
  pages={83--86},
  year={1993},
  publisher={Elsevier}
}

@article{quevedo2026geometrothermodynamics,
  title={Geometrothermodynamics of Black Hole Shadows: A Review},
  author={Quevedo, Hernando and Ladino, Jose Miguel and Romero-Figueroa, Carlos E. and Zaldivar, Sasha A.},
  journal={Entropy},
  year={2026},
  volume={28},
  number={11},
  pages={1284},
  doi={10.3390/e28111284}
}

@article{cai2007unified,
  title={Unified first law and the thermodynamics of the apparent horizon in the FRW universe},
  author={Cai, Rong-Gen and Cao, Li-Ming},
  journal={Physical Review D—Particles, Fields, Gravitation, and Cosmology},
  volume={75},
  number={6},
  pages={064008},
  year={2007},
  publisher={APS}
}

@article{luo2023gravitational,
  title={The gravitational baryogenesis and a new higher-order extended uncertainty principle with parameter adaptability for the minimum length},
  author={Luo, Song-Shan and Feng, Zhong-Wen},
  journal={Annals of Physics},
  volume={458},
  pages={169449},
  year={2023},
  publisher={Elsevier}
}

@article{cai2005first,
  title={First law of thermodynamics and Friedmann equations of Friedmann-Robertson-Walker universe},
  author={Cai, Rong-Gen and Kim, Sang Pyo},
  journal={Journal of High Energy Physics},
  volume={2005},
  number={02},
  pages={050},
  year={2005},
  publisher={IOP Publishing},
  doi={10.1088/1126-6708/2005/02/050}
}

@article{sanchez2025thermodynamics,
  title={Thermodynamics of the FLRW apparent horizon in Einstein-Gauss-Bonnet gravity},
  author={S{\'a}nchez, Luis M and Quevedo, Hernando},
  journal={Journal of High Energy Physics},
  volume={58},
  number={73},
  pages={1--21},
  year={2026},
  publisher={Springer Nature},
  doi={10.1007/s10714-026-03577-4}
}

@article{hayward1998unified,
  title={Unified first law of black-hole dynamics and relativistic thermodynamics},
  author={Hayward, Sean A},
  journal={Classical and Quantum Gravity},
  volume={15},
  number={10},
  pages={3147},
  year={1998},
  publisher={IOP Publishing}
}

@article{cai2009generalized,
  title={Generalized Misner-Sharp energy in f (R) gravity},
  author={Cai, Rong-Gen and Cao, Li-Ming and Hu, Ya-Peng and Ohta, Nobuyoshi},
  journal={Physical Review D—Particles, Fields, Gravitation, and Cosmology},
  volume={80},
  number={10},
  pages={104016},
  year={2009},
  publisher={APS}
}

@article{abdusattar2023phase,
  title={Phase transitions and critical phenomena for the FRW universe in an effective scalar-tensor theory},
  author={Abdusattar, Haximjan and Kong, Shi-Bei and Zhang, Hongsheng and Hu, Ya-Peng},
  journal={Physics of the Dark Universe},
  volume={42},
  pages={101330},
  year={2023},
  publisher={Elsevier}
}

@article{saavedra2025thermodynamic,
  title={Thermodynamic Aspects of FLRW Universe in Einstein--Gauss--Bonnet Domains},
  author={Saavedra, Joel F and Tello-Ortiz, Francisco},
  journal={Progress of Theoretical and Experimental Physics},
  volume={2025},
  number={5},
  pages={053E01},
  year={2025},
  publisher={Oxford University Press}
}

@article{cai2008corrected,
  title={Corrected entropy-area relation and modified Friedmann equations},
  author={Cai, Rong-Gen and Cao, Li-Ming and Hu, Ya-Peng},
  journal={Journal of High Energy Physics},
  volume={2008},
  number={08},
  pages={090},
  year={2008},
  publisher={IOP Publishing}
}

@article{luo2025new,
  title={The new higher-order generalized uncertainty principle and Big Bang nucleosynthesis},
  author={Luo, Song-Shan and Jiang, Qing-Quan and Feng, Zhong-Wen and Zhou, Xia and Mu, Xue-Lin},
  journal={The European Physical Journal Plus},
  volume={140},
  number={4},
  pages={331},
  year={2025},
  publisher={Springer}

}

@article{rodriguez2026interacting,
  title={Interacting Ricci-Type Holographic Dark Energy and Dark Sector Couplings},
  author={Rodriguez-Benites, Carlos and Santa-Mar{\'\i}a, Sergio and Mech{\'a}n-Zurita, Nelson and Llauce-Baldera, Kenyi and Campos-Bocanegra, Arnhol and Nunura-Cotrina, Cristhian and Gonzales-Hernandez, Manuel and Viloria-Le{\'o}n, Vaukelyn and Barrios-Cespedes, Moises and Medina-Gamboa, Fredy and others},
  journal={Physics},
  volume={8},
  number={1},
  pages={24},
  year={2026},
  publisher={MDPI}
}

@article{feng2025stochastic,
  title={The stochastic gravitational wave background from QCD phase transition in the framework of higher-order GUP},
  author={Feng, Zhong-Wen and Li, Long-Xiang and Li, Shi-Yu and Jiang, Qing-Quan and Zhou, Xia},
  journal={arXiv preprint arXiv:2506.07767},
  year={2025}
}

@article{martin2001trans,
  title={Trans-Planckian problem of inflationary cosmology},
  author={Martin, Jerome and Brandenberger, Robert H},
  journal={Physical Review D},
  volume={63},
  number={12},
  pages={123501},
  year={2001},
  publisher={APS}
}

@article{kempf2001perturbation,
  title={Perturbation spectrum in inflation with a cutoff},
  author={Kempf, Achim and Niemeyer, Jens C},
  journal={Physical Review D},
  volume={64},
  number={10},
  pages={103501},
  year={2001},
  publisher={APS}
}

@article{khanday2022effect,
  title={Effect of GUP on the large scale structure formation in the universe},
  author={Khanday, Abdul W and Upadhyay, Sudhaker and Ganai, Prince A},
  journal={The European Physical Journal C},
  volume={82},
  number={12},
  pages={1164},
  year={2022},
  publisher={Springer}
}

@article{giardino2021cosmological,
  title={Cosmological constraints on GUP from modified Friedmann equations},
  author={Giardino, Serena and Salzano, Vincenzo},
  journal={The European Physical Journal C},
  volume={81},
  number={2},
  pages={110},
  year={2021},
  publisher={Springer}
}

@article{gonzalez2026cosmological,
  title={Cosmological dynamics of interacting dark matter-dark energy in generalized Rastall gravity},
  author={Gonzalez-Espinoza, Manuel and Herrera, Ram{\'o}n and Otalora, Giovanni and R{\'\i}os-Morales, Carlos and Rodriguez-Benites, Carlos},
  journal={Nuclear Physics B},
  volume={81029},
  pages={117563},
  year={2026},
  publisher={Elsevier},
  doi = {10.1016/j.nuclphysb.2026.117563}
  }

@article{romero2026geometric,
  title={Geometric Universality and Thermodynamic Microstructure of Real Fluids in a Unified Entropic Framework},
  author={Romero-Figueroa, Carlos E and Ladino, Jose Miguel and Zaldivar, Sasha A and Quevedo, Hernando},
  journal={arXiv preprint arXiv:2607.10076},
  year={2026}
}

@article{RBVector2024,
  author = {Rodriguez-Benites, Carlos and Gonzalez-Espinoza, Manuel and Otalora, Giovanni and Alva-Morales, Manuel},
  title = {Revisiting the dynamics of interacting vector-like dark energy},
  journal = {European Physical Journal C},
  year = {2024}, volume = {84}, pages = {276},
  doi = {10.1140/epjc/s10052-024-12613-z}
}

@article{RBScalar2025,
  author = {Rodriguez-Benites, Carlos and Gonzalez-Espinoza, Manuel and Otalora, Giovanni and Alva-Morales, Manuel},
  title = {Cosmological dynamics in interacting scalar-torsion {$f(T,\phi)$} gravity: Investigating energy and momentum couplings},
  journal = {Physical Review D},
  year = {2025}, volume = {111}, pages = {043506},
  doi = {10.1103/PhysRevD.111.043506}
}

@article{Gao2009Ricci,
  author = {Gao, Changjun and Wu, Fengquan and Chen, Xuelei and Shen, You-Gen},
  title = {Holographic dark energy model from {Ricci} scalar curvature},
  journal = {Physical Review D},
  year = {2009}, volume = {79}, pages = {043511},
  doi = {10.1103/PhysRevD.79.043511}
}

@article{Granda2008Cutoff,
  author = {Granda, L. N. and Oliveros, A.},
  title = {Infrared cut-off proposal for the holographic density},
  journal = {Physics Letters B},
  year = {2008}, volume = {669}, pages = {275--277},
  doi = {10.1016/j.physletb.2008.10.017}
}

@article{Duran2011Ricci,
  author = {Dur{\'a}n, Iv{\'a}n and Pav{\'o}n, Diego},
  title = {Model of interacting holographic dark energy at the {Ricci} scale},
  journal = {Physical Review D},
  year = {2011}, volume = {83}, pages = {023504},
  doi = {10.1103/PhysRevD.83.023504}
}

@article{Fu2012Ricci,
  author = {Fu, Tian-Fu and Zhang, Jing-Fei and Chen, Jin-Qian and Zhang, Xin},
  title = {Holographic {Ricci} dark energy: interacting model and cosmological constraints},
  journal = {European Physical Journal C},
  year = {2012}, volume = {72}, pages = {1932},
  doi = {10.1140/epjc/s10052-012-1932-2}
}

@article{Chimento2011Ricci,
  author = {Chimento, Luis P. and Richarte, Mart{\'i}n G.},
  title = {Interacting dark matter and modified holographic {Ricci} dark energy induce a relaxed {Chaplygin} gas},
  journal = {Physical Review D},
  year = {2011}, volume = {84}, pages = {123507},
  doi = {10.1103/PhysRevD.84.123507}
}

@article{CalderaCabral2009Dynamics,
  author = {Caldera-Cabral, Gabriela and Maartens, Roy and Ure{\~n}a-L{\'o}pez, L. Arturo},
  title = {Dynamics of interacting dark energy},
  journal = {Physical Review D},
  year = {2009}, volume = {79}, pages = {063518},
  doi = {10.1103/PhysRevD.79.063518}
}

@article{Wang2024Interactions,
  author = {Wang, B. and Abdalla, E. and Atrio-Barandela, F. and Pav{\'o}n, D.},
  title = {Further understanding the interaction between dark energy and dark matter: current status and future directions},
  journal = {Reports on Progress in Physics},
  year = {2024}, volume = {87}, pages = {036901},
  doi = {10.1088/1361-6633/ad2527}
}

@article{Awad2014Minimal,
  author = {Awad, Adel and Ali, Ahmed Farag},
  title = {Minimal length, {Friedmann} equations and maximum density},
  journal = {Journal of High Energy Physics},
  year = {2014}, volume = {2014}, number = {06}, pages = {093},
  doi = {10.1007/JHEP06(2014)093}
}

@article{Vikman2005Phantom,
  author = {Vikman, Alexander},
  title = {Can dark energy evolve to the phantom?},
  journal = {Physical Review D},
  year = {2005}, volume = {71}, pages = {023515},
  doi = {10.1103/PhysRevD.71.023515}
}

@article{Mahata2015Dynamics,
  author = {Mahata, Nilanjana and Chakraborty, Subenoy},
  title = {A dynamical system analysis of holographic dark energy models with different {IR} cutoff},
  journal = {Modern Physics Letters A},
  year = {2015}, volume = {30}, pages = {1550134},
  doi = {10.1142/S0217732315501345}
}

@article{Pavon2005Coincidence,
  author = {Pav{\'o}n, Diego and Zimdahl, Winfried},
  title = {Holographic dark energy and cosmic coincidence},
  journal = {Physics Letters B},
  year = {2005}, volume = {628}, pages = {206--210},
  doi = {10.1016/j.physletb.2005.08.134}
}

@article{Planck2020Parameters,
  author = {{Planck Collaboration}},
  title = {{Planck} 2018 results. {VI}. Cosmological parameters},
  journal = {Astronomy \& Astrophysics},
  year = {2020}, volume = {641}, pages = {A6},
  doi = {10.1051/0004-6361/201833910}
}

@article{Caldwell2003Doomsday,
  author = {Caldwell, Robert R. and Kamionkowski, Marc and Weinberg, Nevin N.},
  title = {Phantom energy and cosmic doomsday},
  journal = {Physical Review Letters},
  year = {2003}, volume = {91}, pages = {071301},
  doi = {10.1103/PhysRevLett.91.071301}
}

@article{Jimenez2002Ages,
  author = {Jimenez, Raul and Loeb, Abraham},
  title = {Constraining cosmological parameters based on relative galaxy ages},
  journal = {The Astrophysical Journal},
  year = {2002}, volume = {573}, pages = {37--42},
  doi = {10.1086/340549}
}

@article{Moresco2020Chronometers,
  author = {Moresco, Michele and Jimenez, Raul and Verde, Licia and Cimatti, Andrea and Pozzetti, Lucia},
  title = {Setting the stage for cosmic chronometers. {II}. Impact of stellar population synthesis models systematics and full covariance matrix},
  journal = {The Astrophysical Journal},
  year = {2020}, volume = {898}, pages = {82},
  doi = {10.3847/1538-4357/ab9eb0}
}

@article{Brout2022Pantheon,
  author = {Brout, Dillon and others},
  title = {The {Pantheon+} analysis: cosmological constraints},
  journal = {The Astrophysical Journal},
  year = {2022}, volume = {938}, pages = {110},
  doi = {10.3847/1538-4357/ac8e04}
}

@article{DESI2025DR2,
  author = {Abdul Karim, M. and others},
  title = {{DESI DR2} results. {II}. Measurements of baryon acoustic oscillations and cosmological constraints},
  journal = {Physical Review D},
  year = {2025}, volume = {112}, pages = {083515},
  doi = {10.1103/tr6y-kpc6}
}

@article{Valiviita2008Instability,
  author = {V{\"a}liviita, Jussi and Majerotto, Elisabetta and Maartens, Roy},
  title = {Large-scale instability in interacting dark energy and dark matter fluids},
  journal = {Journal of Cosmology and Astroparticle Physics},
  year = {2008}, volume = {2008}, number = {07}, pages = {020},
  doi = {10.1088/1475-7516/2008/07/020}
}

@article{Kunz2009Degeneracy,
  author = {Kunz, Martin},
  title = {Degeneracy between the dark components resulting from the fact that gravity only measures the total energy-momentum tensor},
  journal = {Physical Review D},
  year = {2009}, volume = {80}, pages = {123001},
  doi = {10.1103/PhysRevD.80.123001}
}

@article{rivadeneira2026cosmological,
  title={Cosmological FLRW phase transitions under exponential corrected entropy},
  author={Rivadeneira-Caro, Rodrigo and Saavedra, Joel F and Tello-Ortiz, Francisco},
  journal={Fortschritte der Physik},
  volume={74},
  number={3},
  pages={e70063},
  year={2026},
  publisher={Wiley Online Library}
}

@article{Lidsey:2009xz,
    author = "Lidsey, James E.",
    title = "{Holographic Cosmology from the First Law of Thermodynamics and the Generalized Uncertainty Principle}",
    eprint = "0911.3286",
    archivePrefix = "arXiv",
    primaryClass = "hep-th",
    doi = "10.1103/PhysRevD.88.103519",
    journal = "Phys. Rev. D",
    volume = "88",
    pages = "103519",
    year = "2013"
}

@article{okcu2024investigation,
  title={Investigation of generalised uncertainty principle effects on FRW cosmology},
  author={{\"O}kc{\"u}, {\"O}zg{\"u}r},
  journal={Nuclear Physics B},
  volume={1004},
  pages={116551},
  year={2024},
  publisher={Elsevier}
}

@article{cohen1999effective,
  title={Effective field theory, black holes, and the cosmological constant},
  author={Cohen, Andrew G and Kaplan, David B and Nelson, Ann E},
  journal={Physical Review Letters},
  volume={82},
  number={25},
  pages={4971},
  year={1999},
  publisher={APS}
}

@article{li2004model,
  title={A model of holographic dark energy},
  author={Li, Miao},
  journal={Physics Letters B},
  volume={603},
  number={1-2},
  pages={1--5},
  year={2004},
  publisher={Elsevier}
}

@article{wang2017holographic,
  title={Holographic dark energy},
  author={Wang, Shuang and Wang, Yi and Li, Miao},
  journal={Physics reports},
  volume={696},
  pages={1--57},
  year={2017},
  publisher={Elsevier}
}

@article{suwa2010observational,
  title={Observational constraints on the interacting Ricci dark energy model},
  author={Suwa, Masashi and Nihei, Takeshi},
  journal={Physical Review D—Particles, Fields, Gravitation, and Cosmology},
  volume={81},
  number={2},
  pages={023519},
  year={2010},
  publisher={APS}
}

@article{myung2007black,
  title={Black hole thermodynamics with generalized uncertainty principle},
  author={Myung, Yun Soo and Kim, Yong-Wan and Park, Young-Jai},
  journal={Physics Letters B},
  volume={645},
  number={5-6},
  pages={393--397},
  year={2007},
  publisher={Elsevier}
}

@article{nouicer2007quantum,
  title={Quantum-corrected black hole thermodynamics to all orders in the Planck length},
  author={Nouicer, Khireddine},
  journal={Physics Letters B},
  volume={646},
  number={2-3},
  pages={63--71},
  year={2007},
  publisher={Elsevier}
}

@article{bahamonde2018dynamical,
  title={Dynamical systems applied to cosmology: dark energy and modified gravity},
  author={Bahamonde, Sebastian and B{\"o}hmer, Christian G and Carloni, Sante and Copeland, Edmund J and Fang, Wei and Tamanini, Nicola},
  journal={Physics Reports},
  volume={775},
  pages={1--122},
  year={2018},
  publisher={Elsevier}
}

@article{aguilar2026interacting,
  title={Interacting generalized Chaplygin--Jacobi gas: thermodynamics approach},
  author={Aguilar-P{\'e}rez, Gilberto and Cruz, Miguel and Fathi, Mohsen and Villanueva, JR},
  journal={The European Physical Journal C},
  volume={86},
  number={5},
  pages={573},
  year={2026},
  publisher={Springer}
}

@article{paliathanasis2025challenging,
  title={Challenging $\Lambda$CDM with higher-order GUP corrections},
  author={Paliathanasis, Andronikos and Leon, Genly and Leyva, Yoelsy and Luciano, Giuseppe Gaetano and Abebe, Amare},
  journal={Journal of High Energy Astrophysics},
  number={51},
  pages={100533},
  year={2026},
  publisher={Elsevier},
  doi={10.1016/j.jheap.2025.100533}
}

@article{cid2024modified,
  title={Modified holographic Ricci interacting dark energy models: dynamical system analysis and Bayesian comparison},
  author={Cid, Antonella and Obreque, Israel},
  journal={The European Physical Journal C},
  volume={84},
  number={6},
  pages={558},
  year={2024},
  publisher={Springer}
}

@article{mishra2019stability,
  title={Stability analysis of an interacting holographic dark energy model},
  author={Mishra, Sudip and Chakraborty, Subenoy},
  journal={Modern Physics Letters A},
  volume={34},
  number={19},
  pages={1950147},
  year={2019},
  publisher={World Scientific}
}

@article{Riess2022SH0ES,
  author  = {Riess, Adam G. and Yuan, Wenlong and Macri, Lucas M. and others},
  title   = {A Comprehensive Measurement of the Local Value of the Hubble
             Constant with 1 km s$^{-1}$ Mpc$^{-1}$ Uncertainty from the
             Hubble Space Telescope and the {SH0ES} Team},
  journal = {Astrophysical Journal Letters},
  volume  = {934},
  pages   = {L7},
  year    = {2022},
  doi     = {10.3847/2041-8213/ac5c5b}
}

@article{Schoneberg2022Olympics,
  author  = {Sch{\"o}neberg, Nils and Franco Abell{\'a}n, Guillermo
             and P{\'e}rez S{\'a}nchez, Andrea and Witte, Samuel J.
             and Poulin, Vivian and Lesgourgues, Julien},
  title   = {The {$H_0$} Olympics: A Fair Ranking of Proposed Models},
  journal = {Physics Reports},
  volume  = {984},
  pages   = {1--55},
  year    = {2022},
  doi     = {10.1016/j.physrep.2022.07.001}
}

\end{document}